%% file: main.tex
\pdfoutput=1
\pdftrailerid{}

\documentclass[11pt,a4paper]{article}
\usepackage[T1]{fontenc}
\usepackage{lmodern}
\usepackage{amsmath,amssymb,amsthm,mathtools}
\usepackage[margin=1.08in]{geometry}
\PassOptionsToPackage{nopatch=footnote}{microtype}
\usepackage{booktabs,array,enumitem,microtype,xcolor}
\usepackage{tikz}
\usepackage[font=small,labelfont=bf,margin=1.5em]{caption}
\usepackage[unicode,colorlinks=true,linkcolor=blue!45!black,citecolor=blue!45!black,urlcolor=blue!45!black]{hyperref}
\hypersetup{pdftitle={Pure three-qubit entanglement already needs infinitely many currencies},pdfauthor={Seth Douglas and Nidhal Mghirbi}}
\newtheorem{mainthm}{Theorem}

\newtheorem{thm}{Theorem}[section]
\newtheorem{lem}[thm]{Lemma}
\newtheorem{prop}[thm]{Proposition}
\newtheorem{cor}[thm]{Corollary}
\newcommand{\tr}{\operatorname{Tr}}
\newcommand{\Sep}{\mathrm{Sep}}
\newcommand{\cl}{\mathrm{cl}}
\newcommand{\cD}{\mathcal D}
\newcommand{\cL}{\mathcal L}
\newcommand{\Tests}{\mathfrak E}
\newcommand{\cS}{\mathcal S}
\newcommand{\eps}{\varepsilon}
\newcommand{\half}{\tfrac12}
\newcommand{\ket}[1]{\lvert #1\rangle}
\newcommand{\bra}[1]{\langle #1\rvert}
\newcommand{\proj}[1]{\ket{#1}\!\bra{#1}}
\newcommand{\D}[2]{\mathsf{D}(#1\Vert #2)}
\newcommand{\Dc}[2]{\mathsf{D}_{\cl}(#1\Vert #2)}
\newcommand{\EPR}{\mathrm{EPR}}
\newcommand{\GHZ}{\mathrm{GHZ}}

\definecolor{sea}{HTML}{086861}
\definecolor{rust}{HTML}{AD411C}
\setlist{leftmargin=*,topsep=4pt,itemsep=3pt,parsep=0pt}
\newcommand{\ac}{\mathbf a}
\newcommand{\bc}{\mathbf b}
\newcommand{\net}{\mathbf z}
\newcommand{\Wt}{\mathrm W}
\newcommand{\cost}{\gamma_p}
\newcommand{\cB}{\mathcal B}
\newcommand{\cf}{\mathcal F}
\newcommand{\cut}{\mathcal W}
\newcommand{\dif}{\mathrm d}
\newcommand{\ii}{\mathrm i}
\newcommand{\Trnorm}[1]{\lVert #1\rVert_1}

\title{\vspace{-2.5em}Pure three-qubit entanglement\\already needs infinitely many currencies}
\author{\begin{tabular}{@{}c@{\qquad}c@{}}Seth Douglas & Nidhal Mghirbi\\[-1pt]\small\href{https://orcid.org/0009-0007-4708-3252}{0009-0007-4708-3252} & \small\href{https://orcid.org/0009-0005-6534-1118}{0009-0005-6534-1118}\end{tabular}\\[3pt]\normalsize\href{https://finite.works}{finite.works}}
\date{\normalsize December 2026\vspace{-1.2em}}
\makeatletter
\renewcommand{\tableofcontents}{%
  \par\medskip\noindent\textbf{\contentsname}\par\smallskip
  \renewcommand{\l@section}[2]{\noindent\textbf{##1}\hfill\textbf{##2}\par}%
  \renewcommand{\numberline}[1]{\makebox[1.9em][l]{##1}}%
  \setlength{\baselineskip}{11.4pt}%
  \@starttoc{toc}}
\makeatother
\begin{document}
\maketitle
\begingroup
\renewenvironment{abstract}{\small\noindent\textbf{Abstract.}\enspace\ignorespaces}{\par\medskip}
\begin{abstract}
Bennett, Popescu, Rohrlich, Smolin and Thapliyal asked whether a finite set of entangled states can reversibly generate all pure states of three parties. We prove that $k$ pure generators of arbitrary finite local dimensions cover at most $k$ members of a one-parameter family of three-qubit Rohrlich states. Thus no finite list suffices. Gu, Wang and Qiu (arXiv:2612.22293v1) prove the same sharp count for nonnegative supply rates, even at fixed joint trace-distance error below one. We allow generators on both sides of each conversion at bounded rates. Only the net rates must match, and they may be signed. We require vanishing trace distance on the entire output and allow collective local operations, unlimited classical communication and sublinear quantum communication. We prove the existence of fully additive, asymptotically continuous measures on pure triples that are monotone on average under local operations and classical communication. Their values on this family coincide, after reparametrization, with the linearly independent curves of Gu, Wang and Qiu. Lean verifies the count, its no-finite-list corollary and the additive-measure theorem, including the formula on the family. The sum of each measure's values on the three Bell links exceeds two, meeting Vrana's criterion. The three links together with GHZ and W fail for every interior member, even with signed exchanges. For a family of antisymmetric purifications we bound the loss on a round trip through any fixed finite list.
\end{abstract}
\endgroup
\noindent
GHZ and the three Bell pairs were once conjectured to suffice~\cite[p.~1]{avc}. Even three qubits require infinitely many currencies~\cite{gwq}. We prove the sharp count with signed net rates.
\newcommand{\publicationnote}{%
\begin{center}\small\begin{minipage}{.96\linewidth}\centering
The language models Claude Opus 5.5, Claude Fable 5.2, GPT-6.2 Sol, GPT-6.2 Astra and GPT-6.3 Astra assisted with this work. The authors take responsibility for every claim (see How this work was done).
\par\smallskip\phantomsection\label{archive}\href{https://arxiv.org/abs/2612.23769}{arXiv:2612.23769}. Archive, programs and Lean sources at \href{https://doi.org/10.5281/zenodo.25204142}{doi:10.5281/zenodo.25204142}.\par
The one-sided exclusion and round-trip bounds for antisymmetric purifications (Theorems~\ref{thmc} and~\ref{thmd}) were first deposited there in version~1.0.0 (14~December 2026, 17:26:05~UTC). Theorem~\ref{thma} for three qubits was first deposited there in version~2.0.0 (15~December 2026, 01:48:18~UTC).
\end{minipage}\end{center}}
\publicationnote
\noindent{\small\textit{Keywords}\quad three-qubit entanglement, reversible entanglement generating set, MREGS, LOCC\par
\par}
{\small\tableofcontents}
\clearpage
\setlength{\abovedisplayskip}{6.5pt plus 2pt minus 2pt}
\setlength{\belowdisplayskip}{6.5pt plus 2pt minus 2pt}
\setlength{\belowdisplayshortskip}{4pt plus 2pt minus 2pt}
\input{introduction}
\input{context}
\input{comparison}
\input{cost}
\input{evaluation}
\input{counting}
\enlargethispage{0.5\baselineskip}
\input{additivity}
\clearpage
\normalsize
\input{antisymmetric}
\input{products}
\input{rates}
\input{signed}
\input{discussion}

\appendix
{\small\input{checks}}
\input{lean}
\clearpage
\input{references}
\end{document}

%% file: introduction.tex
\section{How many currencies does entanglement need?}\label{intro}

Two laboratories can turn many copies of a pure state into Bell pairs and recover the state at the same leading rate. The entropy of either laboratory gives the optimal number of pairs per copy~\cite[pp.~1--2]{bbps}. Can three laboratories keep such accounts with a finite list of states? Bennett and coauthors posed the question in these terms~\cite[p.~5]{bprst}.
\begin{quote}\small
\textquotedblleft Whether this classification can be extended to cover general $m$-partite states for $m>2$ while maintaining a finite repertoire size is an open question.\textquotedblright
\end{quote}

A tempting answer is to count Bell pairs on each link. Write $S_A,S_B,S_C$ for the local entropies. Assign $(S_A+S_B-S_C)/2$ pairs per copy to $AB$ and use the cyclic rates on the other links. Purity and subadditivity make the rates nonnegative. Each laboratory sees its entropy exactly matched by its two incident rates.

Gu, Wang and Qiu~\cite[Theorem~1]{gwq} and the present paper show that every finite list misses some three-qubit target. The obstruction already appears when two laboratories share a bit and the third keeps a quantum record of it. Varying the quality of that record gives more independent constraints than any finite list of rates can satisfy.

\subsection{A qubit that records a bit}

Suppose $A$ and $B$ share the same bit in superposition. Laboratory $C$ holds one of two quantum records of that bit. Vary just their inner product $d$. With $0<d<1$, put
\begin{equation}\label{stateX}
\begin{aligned}
 \ket{X_d}
 &=\frac{\ket{00}\ket{c_+}+\ket{11}\ket{c_-}}{\sqrt2}
  =\sqrt{\lambda_+}\ket{\Phi_+}\ket0+\sqrt{\lambda_-}\ket{\Phi_-}\ket1,\\
 \ket{c_\pm}&=\sqrt{\lambda_+}\ket0\pm\sqrt{\lambda_-}\ket1,\qquad
 \lambda_\pm=\frac{1\pm d}{2},\qquad
 \ket{\Phi_\pm}=\frac{\ket{00}\pm\ket{11}}{\sqrt2}.
\end{aligned}
\end{equation}
Swap $A$ and $C$ in the Bell expansion. This gives the Rohrlich state $\ket{R_\omega}$ of Groisman, Linden and Popescu~\cite[Eqs.~(1), (19)--(20)]{glp} with $\omega=(1-d)/2$ in place of their probability parameter. The Bell vectors are symmetric under exchange of their two qubits. Without any swap, our $X_d$ is exactly $\chi_{(1-d)/2}$ in~\cite[Eq.~(1)]{gwq}.

The records are linearly independent. An invertible map at $C$ sends them to $\ket0,\ket1$, so every $X_d$ belongs to the class of $\ket{\GHZ}=(\ket{000}+\ket{111})/\sqrt2$ under invertible local maps. The endpoints are GHZ up to local unitaries at $d=0$ and a Bell pair on $AB$ at $d=1$.

\subsection{Reversible generation and net rates}\label{exchange}

A \emph{triple} is a pure state shared by $A,B,C$ in arbitrary finite local dimensions. For a list $\cL=(g_1,\ldots,g_k)$ of triples write \mbox{$G(\ac)=\bigotimes_{i=1}^k g_i^{\otimes a_i}$} for nonnegative integer counts. Each laboratory may act collectively on its registers. We allow local operations and unlimited classical communication (LOCC), including limits of finite protocols in trace distance on the designated outputs with any requested classical flags. At block size $n$ we also allow $o(n)$ qubits of communication in total on each branch.

A pure triple $\psi$ admits a \emph{two-sided exchange} at net rate $\net\in\mathbb R^k$ if
\begin{equation}\label{twolegs}
\begin{aligned}
 \psi^{\otimes n}\otimes G(\bc_n)&\longrightarrow G(\ac_n),
 &(\ac_n-\bc_n)/n&\longrightarrow\net,\\
 G(\ac'_m)&\longrightarrow\psi^{\otimes m}\otimes G(\bc'_m),
 &(\ac'_m-\bc'_m)/m&\longrightarrow\net .
\end{aligned}
\end{equation}
The block sizes $n,m$ tend to infinity along possibly different sequences. All four count vectors divided by their own block sizes must stay bounded. Only the indicated differences need converge. Each arrow requires vanishing trace distance $\half\Trnorm{\rho_{\rm out}-\rho_{\rm ideal}}$ on the entire designated output.

\emph{Ordinary reversible generation} takes $\bc_n=\bc'_m=0$. A \emph{reversible entanglement generating set} for a target class generates every member in this ordinary sense. For each target a single finite sublist must cover both sequences, including types used at zero limiting rate. A set of least cardinality is a \emph{minimal reversible entanglement generating set} (MREGS)~\cite[Sec.~III.B]{bprst}. We impose the same finite support condition for two-sided exchanges.

Bennett et al.\ allow asymptotic rounding and discuss negative exponents~\cite[Eqs.~(18), (21), (24), (30) and p.~12]{bprst}. Ac\'{\i}n, Vidal and Cirac allow a type on both sides~\cite[Eq.~(4) and note~6]{avc}. The separate rates in~\eqref{twolegs} may even oscillate. For example, one can borrow and return $n$ extra copies on alternate forward blocks.

\paragraph{Additive tests.}
Write $\Tests$ for the real-valued functions $E$ on triples with $E(\GHZ)=1$ and the following three properties. A format is a triple of local dimensions, with total dimension $L$ their product. Logarithms are base two except $\ln$.
\begin{itemize}
\item \emph{Full additivity} means $E(\psi\otimes\varphi)=E(\psi)+E(\varphi)$ for any two triples.
\item \emph{Monotonicity on average under LOCC} means $E(\psi)\ge\sum_j w_j E(\varphi_j)$ for every LOCC instrument with pure outputs $\varphi_j$ of probabilities $w_j$. Rounds may be adaptive and formats may depend on the branch. Use an integral for general outcomes. Then the output must depend measurably on the outcome. For any finite collection of disjoint measurable events, each with one output format, the integrals of the output projectors over these events must be simultaneous trace-distance limits of flagged outputs of finite LOCC protocols that discard all other outcomes.
\item \emph{Asymptotic continuity} means uniform continuity of $E/(1+\log L)$ on the disjoint union of formats~\cite[Definition~3.13]{vdual}. Use purified distance within each format, equal on pure states to trace distance, and distance one between formats.
\end{itemize}

\subsection{The count and the measures}

The number of independent rates bounds the number of overlaps a list can cover.
\begin{mainthm}[Three qubits]\label{thma}
A list of $k$ triples admits~\eqref{twolegs} for at most $k$ distinct states $X_d$ with $0<d<1$, even if the generators have larger local dimensions.
\end{mainthm}
Among the $k+1$ overlaps $j/(k+2)$, \mbox{$1\le j\le k+1$}, every list of length $k$ misses at least one. Listing the $k$ desired family members themselves attains the bound.

Gu, Wang and Qiu~\cite[Theorem~1 and Sec.~S6.3]{gwq} obtain the same
sharp count for ordinary generation. Their count permits a joint
trace-distance error bounded away from one along a subsequence in each
direction and extends to mixed generators under separable channels.
In~\eqref{twolegs} we require vanishing error and allow bounded
gross rates on both sides with only their signed differences convergent.
\begin{cor}\label{noregs}
There is no finite MREGS for pure three-qubit states.
\end{cor}
Indeed ordinary generation is a special case of~\eqref{twolegs}.

Equation~\eqref{profile} assigns each overlap $d$ a curve $A_d(p)$ for $1<p<2$. With $u=(1-d)/2$ and $s=2/p-1$, this is the curve $h_2(u)+b_u(s)$ of Gu, Wang and Qiu~\cite[Theorem~3 and Eq.~(S314)]{gwq}. Each curve approaches one as $p$ decreases to one. The deficit for the largest overlap decays slowest, so it cannot cancel. The operational step is to show that every curve generated by the list lies in the same space of dimension at most $k$.

\begin{mainthm}[Additive measures]\label{thmb}
For $1<p<2$ there exist fully additive measures $E_p\in\Tests$. Their profiles $A_d\colon p\mapsto E_p(X_d)$ in~\eqref{profile} are linearly independent over $\mathbb R$ for distinct $d\in(0,1)$.
\end{mainthm}

We extend these values to fully additive measures on arbitrary pure triples by a limiting argument. These values distinguish states even when all the local entropies admit an explanation in terms of Bell pairs. Start with the three Bell links and add any generators individually symmetric under exchange of $B,C$ up to local unitaries. The list misses every $X_d$ in reversible generation (Corollary~\ref{symmetry}). Even adding GHZ and \mbox{$\ket{\Wt}=(\ket{100}+\ket{010}+\ket{001})/\sqrt3$} leaves $X_{1/2}$ outside reversible generation.

\paragraph{Related results.}
Brand\~ao stated the three-qubit obstruction for one-way communication along $A\to B\to C$ in 2009.\footnote{\label{brandao}F.~G.~S.~L. Brand\~ao, \emph{On Minimum Reversible Entanglement Generating Sets}, talk at Cambridge, \mbox{16 November 2009}, slides~20, 24--31 and 34--35. \href{https://web.archive.org/web/20260606224230id_/http://fernandobrandao.org/mregs-cambridge.pdf\#page=20}{Archived slides} and \href{https://fernandobrandao.org/mregs-cambridge.pdf}{author's original link}.} Ac\'{\i}n, Vidal and Cirac ruled out GHZ with the three Bell links in larger dimensions~\cite[Eqs.~(7)--(14)]{avc}. For the family~\eqref{stateX}, Groisman, Linden and Popescu ruled out a particular concentration method~\cite[pp.~6--7]{glp}.

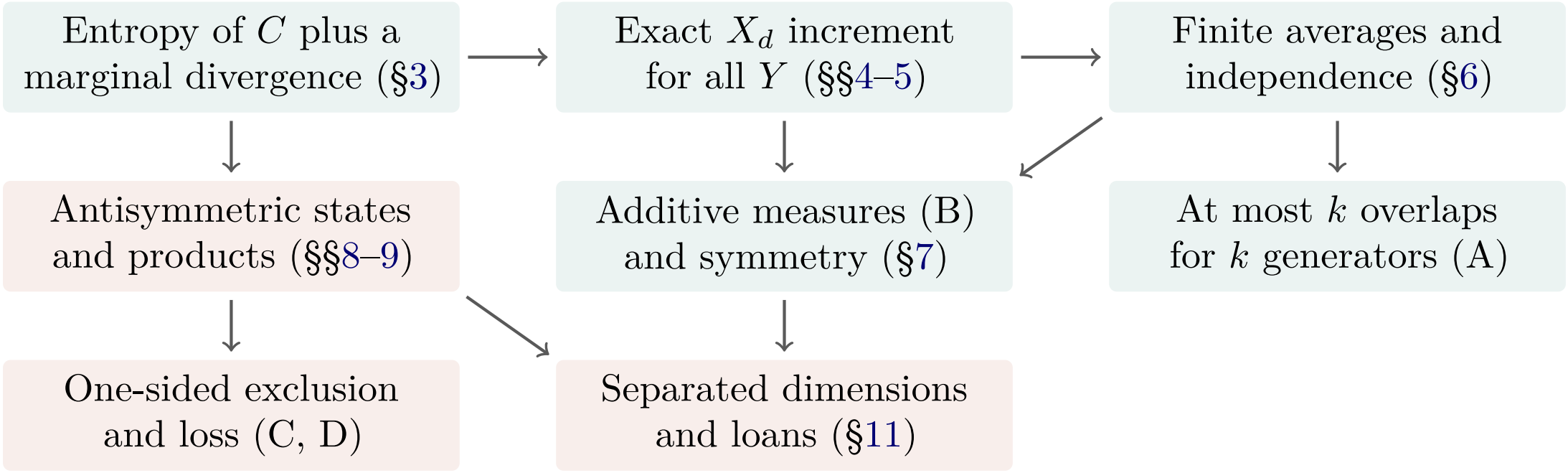
\begin{figure}[ht]
\centering
\begin{tikzpicture}[x=1cm,y=1cm,font=\small,
 box/.style={rounded corners=2pt,fill=sea!8,align=center,minimum height=1.02cm,text width=4.0cm,inner sep=3pt},
 flow/.style={->,thick,black!65,shorten >=2pt,shorten <=2pt}]
 \node[box] (start) at (0,0) {Entropy of $C$ plus a\\marginal divergence (\S\ref{sec:comparison})};
 \node[box] (exact) at (5.1,0) {Exact $X_d$ increment\\for all $Y$ (\S\S\ref{sec:cost}--\ref{sec:eval})};
 \node[box] (list) at (10.2,0) {Finite averages and\\independence (\S\ref{sec:count})};
 \node[box,fill=rust!9] (anti) at (0,-1.65) {Antisymmetric states\\and products (\S\S\ref{sec:anti}--\ref{sec:products})};
 \node[box,fill=rust!9] (loss) at (0,-3.3) {One-sided exclusion\\and loss (C, D)};
 \node[box,fill=rust!9] (signed) at (5.1,-3.3) {Separated dimensions\\and loans (\S\ref{sec:signed})};
 \node[box] (global) at (5.1,-1.65) {Additive measures (B)\\and symmetry (\S\ref{sec:add})};
 \node[box] (result) at (10.2,-1.65) {At most $k$ overlaps\\for $k$ generators (A)};
 \draw[flow] (start)--(exact); \draw[flow] (exact)--(list); \draw[flow] (list)--(result);
 \draw[flow] (exact)--(global); \draw[flow] (start)--(anti); \draw[flow] (anti)--(loss);
 \draw[flow] (list.south west)--(global.north east);
 \draw[flow] (anti.south east)--(signed.north west);
 \draw[flow] (global)--(signed);
\end{tikzpicture}
\caption{How the proofs fit together. Finite averages suffice for A. A limit gives the measures in B. The same averages with one longer side handle loans in larger dimensions.}\label{routes}
\end{figure}

\paragraph{Reading guide.} Figure~\ref{routes} shows the dependencies.
Section~\ref{sec:context} compares earlier results and states the bounds for larger systems. For Theorem~\ref{thma} read Sections~\ref{sec:comparison}--\ref{sec:count}, or start at Section~\ref{sec:count} taking Proposition~\ref{exact} as input. Section~\ref{sec:add} proves Theorem~\ref{thmb} and the swap exclusion. For the round trip go from Section~\ref{sec:comparison} to Sections~\ref{sec:anti}--\ref{sec:rates}. Section~\ref{sec:signed} returns to two-sided exchanges.

%% file: context.tex
\section{Earlier proposals and the cost of a round trip}\label{sec:context}

Bennett et al.\ reported no known upper bound on the size of an MREGS for more than two parties~\cite[abstract and Sec.~III.B]{bprst}. Linden, Popescu, Schumacher and Westmoreland excluded reversible conversion of GHZ to a combination of Bell pairs. When one party acts, the other two can gain at most as much relative entropy of entanglement as the acting party loses in entropy~\cite[Eq.~(22)]{lpsw}.

Galv\~ao, Plenio and Virmani showed that asymptotic additivity of the relative entropy of entanglement for two-qubit states would rule out GHZ and the three Bell links as an MREGS for three qubits~\cite[Theorem~1 and Sec.~IV]{gpv}. Gu, Wang and Qiu~\cite[Eqs.~(S296)--(S300)]{gwq} give a strict gap between the regularized and single-copy relative entropies of entanglement of a two-qubit marginal of the Galv\~ao--Plenio--Virmani example. Ac\'{\i}n, Vidal and Cirac excluded this list even with signed balances in higher dimensions, using purifications of entangled edge states with positive partial transpose (PPT). They asked \textquotedblleft whether a finite MREGS exists for three-partite states\textquotedblright~\cite[Eqs.~(7)--(14), (32) and p.~4]{avc}. Under PPT-preserving operations, Ishizaka and Plenio excluded reversible generation of GHZ from W and the Bell links~\cite[Eqs.~(12)--(17)]{ip}. They and Smolin, Verstraete and Winter noted that infinitely many resources might be necessary~\cite[p.~1]{ip}, \cite[p.~1]{svw}. Horodecki et al.~\cite[p.~51]{hhhh} and, in a 2024 preprint, Horodecki, Rudnicki and \.Zyczkowski~\cite[Sec.~III.D, p.~13]{hrz} described the three-qubit MREGS problem as open in those accounts. Locators refer to the linked preprints where available.

\paragraph{Communication restrictions and announcements.}
On slide~20 of his \hyperref[brandao]{Cambridge talk}, Brand\~ao states that there is no finite MREGS for three qubits when messages follow $A\to B\to C$. His proof sketch (slides~24--31) uses the fact that $C$ cannot send messages back. Tracing out $C$ then leaves a one-way protocol from $A$ to $B$, which preserves extendibility of the $AB$ marginal to any given number of copies of $B$. As Brand\~ao notes on \href{https://web.archive.org/web/20260606224230id_/http://fernandobrandao.org/mregs-cambridge.pdf\#page=34}{slide~34}, general LOCC need not preserve this property. The statement for unrestricted communication on \href{https://web.archive.org/web/20260606224230id_/http://fernandobrandao.org/mregs-cambridge.pdf\#page=35}{slide~35} assumes a conjecture about bipartite mixed states and concerns $3\times3\times2$ systems.

In the 2010 Enlight slides, Brand\~ao and Plenio list an announcement
by Brand\~ao of an LOCC exclusion for finite sets of three-qubit
states~\cite[slide~27, item~3]{bp2010}. The slide gives no proof.
Brand\~ao and Datta~\cite[p.~1 and Ref.~22]{bd2011} refer to a
manuscript in preparation. See also~\cite[Refs.~18--19]{gwq}. Both~\cite[Sec.~S5]{gwq} and
Theorem~\ref{thma} allow sublinear quantum communication.

\paragraph{The Rohrlich states.}\label{rohrlich}
Linden, Popescu, Schumacher and Westmoreland considered~\eqref{stateX} with the parties relabeled. They proposed extracting $h_2(\lambda_-)$ GHZ states and $1-h_2(\lambda_-)$ Bell pairs on $AB$ per copy, where $h_2$ denotes binary entropy~\cite[Eq.~(26) and following paragraph]{lpsw}. Groisman, Linden and Popescu excluded the standard concentration method for this proposal. They stressed that this \textquotedblleft does not however settle the question\textquotedblright~\cite[abstract, Eqs.~(19)--(21) and pp.~6--7]{glp}.

Smolin, Verstraete and Winter achieved the optimal GHZ rate $h_2(\lambda_-)$ with no Bell output. They noted that it was unknown whether the joint yield in their Eq.~(5) was achievable~\cite[Example~10]{svw}. Vrana and Christandl revisited GHZ distillation for the same family~\cite[Eq.~(96) and following paragraph]{vc}. In both papers take the weight of $\ket{\Phi_+}$ to be $\lambda_-$. After relabeling the parties, a bit flip at $C$ and a phase flip at $A$ give~\eqref{stateX}. Gu, Wang and Qiu~\cite[Fig.~1 and Sec.~S6.2]{gwq} exclude that joint
yield and the reverse formation at the same rates. Their
Theorem~1 and our Theorem~\ref{thma} give the sharp finite-list count
on this family. Corollary~\ref{symmetry} rules out even signed exchanges for every $X_d$
with the three Bell links and any additional generators that are individually
invariant up to local unitaries under the swap of $B$ and $C$.

\subsection{Which measures distinguish the states?}

The reversible superpositions of Vidal, D\"ur and Cirac have branch supports orthogonal at every laboratory~\cite[Eq.~(7)]{vdc}. In~\eqref{stateX} the records overlap at $C$. The quantum functionals of Christandl, Vrana and Zuiddam are monotone under tensor restriction, the order given by local linear maps~\cite[Theorem~3.30 and Corollary~3.31]{cvz}. Since invertible local maps connect every two $X_d$, these functionals are constant on the family.

\paragraph{Why the error criterion matters.}
Jensen and Vrana study exact outputs with a constraint on success probability~\cite[Theorems~2.16 and~3.1]{jv}. Their spectral points include Vrana's family~\cite[Theorem~1.1]{vfamily}. For scaling exponent $\alpha<1$ the normalized logarithm on $\sum_j\sqrt{w_j}\ket{jjj}$ gives the R\'enyi entropy of $w$~\cite[Proposition~3.2]{jv}. With weight $1-1/n$ and $2^n$ further weights $1/(n2^n)$, it is at least $n-\alpha\log n/(1-\alpha)$. The log dimension is $O(n)$ and the distance to a product is $1/\sqrt n$, violating asymptotic continuity. At $\alpha=1$ the spectral point is constant on normalized states~\cite[Proposition~3.6]{jv}.

For Vrana's family the smoothed limits of Bug\'ar are weighted sums of marginal entropies~\cite[Corollary~4.7 and Remark~4.8]{bugar}. Multipartite squashed entanglement also reduces to local entropies here. Every extension of a pure state factors, so the conditional multipartite information in Yang et al.~\cite[Definition~3, Eq.~(29)]{sq} equals $S_A+S_B+S_C$. All such linear combinations agree with the Bell rates in Section~\ref{intro}.

Vrana characterized assisted vanishing-error rates between pure states by normalized, fully additive, asymptotically continuous measures monotone on average under LOCC~\cite[Theorem~1.1]{vdual}. The explicit three-party examples he gives on page~16 are marginal entropies. Vrana asks for a normalized measure in this class whose values on the three Bell links sum to a number other than two~\cite[p.~16]{vdual}. Corollary~\ref{bells} gives such a measure for each $1<p<2$.

\subsection{What can be recovered?}

Failure of exact rate balance leaves a quantitative question. How many copies can be recovered if all that passes between the protocols is a product of generators? For an integer $D\ge3$, let $C$ store an unordered pair from $1,\dots,D$ and set
\begin{equation}\label{state}
 \ket{\Psi_D}=\binom D2^{-1/2}\sum_{i<j}
       \frac{\ket{ij}-\ket{ji}}{\sqrt2}\otimes\ket{\{i,j\}}_C.
\end{equation}
Put $s_D=\log\binom D2$, $b_D=\log[(D+1)/(D-1)]$ and $c_0=\half\log(4/3)$.
For each generator let $u_i$ be the relative entropy of its $AB$ marginal to the separable states. Fix a product of two local informationally complete measurements for this entry. Let $v_i$ be the minimum classical relative entropy from the measured marginal to a measured separable state. Set
\[
 K=\max\big(\{1\}\cup\{u_i/v_i:v_i>0\}\big).
\]
This constant depends only on the list and the chosen measurements. Every entangled marginal has $v_i>0$. Section~\ref{sec:products} explains why the comparison survives collective use of the list.

\begin{mainthm}[One-sided exclusion]\label{thmc}
For a fixed finite list and $K$ as above, ordinary reversible generation of $\Psi_D$ fails whenever $D\ge3$ and $K b_D<c_0$.
\end{mainthm}

Let $\mathcal R_{\cL}(D)$ be the supremum of $\liminf_{n\to\infty}m(n)/n$ over sequences of counts $\ac(n)$ and output sizes $m(n)$, all nonnegative integers, for which
\begin{equation}\label{trip}
    \Psi_D^{\otimes n}\longrightarrow G(\ac(n))\longrightarrow\Psi_D^{\otimes m(n)}
\end{equation}
has vanishing whole-output error on each leg and $o(n)$ total quantum communication. The second protocol starts on the ideal product. Contractivity bounds the composed error by the sum of the two errors. There is no rate restriction on the intermediate counts.

\begin{mainthm}[Round-trip loss]\label{thmd}
For all $D\ge3$ and $K$ as above,
\[
 \mathcal R_{\cL}(D)\le \frac{s_D+b_D}{s_D+c_0/K}.
\]
If the list contains Bell links $AC$ and $BC$, then for $D=2^\ell$ with integer $\ell\ge2$,
\[
 \frac{c_0/K-b_D}{s_D+c_0/K}\le 1-\mathcal R_{\cL}(D)\le\frac1\ell .
\]
The left bound is asymptotic to $c_0/(2K\ell)$, so the loss has order $1/\ell$.
\end{mainthm}

In Theorems~\ref{thmc} and~\ref{thmd} one may replace $b_D$ by the smaller $\log(1+2/D)$ throughout, by Proposition~\ref{sep}.

Allowing loans changes the argument. Section~\ref{sec:signed} shows that, for any fixed list, only finitely many $D$ admit a two-sided exchange for $\Psi_D$. Table~\ref{symbols} collects the notation for both families.

\begin{table}[ht]
\caption{Notation for overlap $0<d<1$ and dimension $D\ge3$.}\label{symbols}
\centering\small
\begin{tabular}{@{}p{.29\linewidth}p{.65\linewidth}@{}}
\toprule
Symbols & Meaning\\
\midrule
$\cL,k,G(\ac),\net$ & List, length, product with counts $\ac$, net rate in~\eqref{twolegs}\\
$X_d,\rho_d,\lambda_\pm$ & Qubit target, its $AB$ marginal and Bell probabilities\\
$Z,L,t,f_L$ & Entropy at $C$, total dimension excluding $Y$, distance, bound\\
$Y,\Delta_Y,\cut,\cf$ & Spectator, increment, marginal divergence and sum with $Z$\\
$p,\gamma_p,\cB_p,W_p,F_p$ & Schatten exponent, cost, ball, divergence and sum with $Z$\\
$r,\tau_\pm,y_\pm,H$ & Amplitude ratio, comparison eigenvalues, weights, dual matrix\\
$M_N,A_d,E_p,\Tests$ & Box average, exact curve, additive test and class of tests\\
\midrule
$\Psi_D,\alpha_D,P_D,s_D$ & Purification, marginal, support projector and cut entropy\\
$\Gamma,\sigma_+,\sigma_0,R_D$ & Partial transpose, two separable states and a witness\\
$U,V,u_i,v_i,K$ & Two divergences, entry values and comparison constant\\
$b_D,c_0,\mathcal R_{\cL}(D)$ & Upper and lower bounds per copy and recovery rate\\
$h_D,n_D,\mathcal I$ & Half the dimension, crossing count and announced subset\\
$\beta,\nu,N_\theta$ & Separable base norm, transposed trace norm and interpolation\\
$W^{(\theta)},F^{(\theta)},a_\theta,\ell_\theta$ & Divergence, sum with $Z$, upper and lower bounds\\
\bottomrule
\end{tabular}
\end{table}

%% file: comparison.tex
\section{A marginal bound uniform in an extra state}\label{sec:comparison}

A measurement at $C$ can leave $AB$ more entangled in every branch. Measuring GHZ in the $\ket{\pm}=(\ket0\pm\ket1)/\sqrt2$ basis at $C$ turns a separable marginal into a Bell pair, at a cost of one bit of entropy at $C$. We use the entropy accounting of Linden et al.~\cite[Eq.~(22) and discussion thereafter]{lpsw} for comparison operators whose traces can be less than one.

We use the same label for a pure state and its projector. For a state $\rho$ and $T\ge0$ put
\[
 \D{\rho}{T}=\tr\rho(\log\rho-\log T),
\]
with value $+\infty$ unless $\operatorname{supp}\rho\subseteq\operatorname{supp}T$. Rescaling $T$ by $w>0$ subtracts $\log w$. Thus data processing under channels follows by normalizing $T$. Write $S$ for von Neumann entropy and $h_2$ for binary entropy.

\subsection{Which comparison sets work?}

In each pair of finite dimensions let $\cB$ be a convex set of positive operators of trace at most one, containing all normalized separable states $\Sep$ across $A:B$. Require closure under tensor products and the following property for each local instrument $(\Lambda_j)$ on $A$ or $B$, including changes of dimension. For $T\in\cB$ there are $\omega_j\ge0$ with $\sum_j \omega_j\le1$ and $\Lambda_j(T)\in \omega_j\cB$ in the respective output spaces. We also require local partial traces to preserve feasibility. This follows from the instrument property for sets closed under scaling down, and directly for $\Sep$.

Define the divergence, the cut entropy and their sum by
\begin{equation}\label{generic}
 \cut(\rho)=\inf_{T\in\cB}\D{\rho}{T},\quad
 Z(\psi)=S(\psi_C)=S(\psi_{AB}),\quad
 \cf(\psi)=Z(\psi)+\cut(\psi_{AB}).
\end{equation}
Normalization of the second argument gives the lower bound $0\le\cut(\rho)$. Comparison with the maximally mixed state gives $\cut(\rho)\le\log\dim(AB)-S(\rho)$. In particular, $0\le\cf(\psi)\le\log L$ for total dimension $L$.

\begin{lem}[Local instruments]\label{mon}
Both $Z$ and $\cf$ are monotone on average on pure branches. The sum $\cf$ is subadditive on arbitrary tensor products.
\end{lem}
\begin{proof}
Entropy concavity on the unmeasured side of the cut proves the assertion for $Z$. For a move at $A$ or $B$, put $\rho=\psi_{AB}$, $\Lambda_j(\rho)=w_j\rho_j$ and $T_j=\Lambda_j(T)$. Retaining the outcome as a classical flag and using the block form of the logarithm gives
\begin{equation}\label{flag}
 \D{\rho}{T}\ge \sum_j w_j\log(w_j/\omega_j)+
 \sum_j w_j\D{\rho_j}{T_j/\omega_j}\ge\sum_j w_j\cut(\rho_j).
\end{equation}
The log-sum inequality makes the first sum nonnegative. Omit zero-probability branches. If $w_j>0=\omega_j$, then $T_j=0$ and the input divergence is infinite by data processing. Thus it suffices to use the display for finite input divergence. Take the infimum over $T$.

For a move at $C$ the new marginals average to $\rho$. On pure branches the sum in~\eqref{generic} is a concave function of the marginal, since
\begin{equation}\label{mix}
 S(\rho)+\cut(\rho)=\inf_{T\in\cB}(-\tr\rho\log T).
\end{equation}
Mixing $T$ with a vanishing fraction of the maximally mixed state permits restriction to full rank. This proves the remaining monotonicity. Tensoring comparison operators proves subadditivity by additivity of relative entropy on products.
\end{proof}

\subsection{The cost of a change with a spectator present}

Call a pure triple $Y$ left untouched in the three laboratories a \emph{spectator}. We need a bound on the increment
$\Delta_Y\cf(\psi)=\cf(\psi\otimes Y)-\cf(Y)$ that stays useful for arbitrarily large $Y$.
Partial trace on $AB$ and subadditivity give
\begin{equation}\label{inc}
 Z(\psi)\le\Delta_Y\cf(\psi)\le\cf(\psi).
\end{equation}
There is equality throughout when $\psi_{AB}$ is separable. A local isometry preserves $\cf$, since a local channel can undo it on its image.

\begin{lem}[Uniform continuity]\label{continuity}
For $\psi,\psi'$ of total dimension $L$ and trace distance $t$,
\[
 |\Delta_Y\cf(\psi)-\Delta_Y\cf(\psi')|\le 2f_L(t),\qquad
 f_L(t)=t\log L+(1+t)h_2\bigl(t/(1+t)\bigr).
\]
The bound for $Z$ alone is $f_L(t)$. Neither estimate counts the dimension of $Y$.
\end{lem}
\begin{proof}
Fix a bipartite spectator marginal $\sigma$. Discarding the varied registers and tensoring candidates give
\[
 0\le J_\sigma(\rho):=\cut(\rho\otimes\sigma)-\cut(\sigma)\le\cut(\rho)\le\log L .
\]
For $\bar\rho=(1-\delta)\rho_0+\delta\rho_1$, let an overbar on values denote their weighted average. Joint convexity and convexity of $\cB$ give the upper bound below. Concavity in~\eqref{mix} on the product with $\sigma$ and entropy of mixing give the lower bound. Thus
\[
 \overline{J_\sigma}-h_2(\delta)\le J_\sigma(\bar\rho)\le\overline{J_\sigma},
 \qquad \overline S\le S(\bar\rho)\le\overline S+h_2(\delta).
\]
Following Winter~\cite[Lemma~7 and proof of Corollary~8]{winter}, write $\rho-\rho'=t(\omega_+-\omega_-)$ at distance $t>0$, with normalized positive and negative parts. Evaluate both bounds at
\[
 \frac{\rho+t\omega_-}{1+t}=\frac{\rho'+t\omega_+}{1+t}.
\]
After multiplication by $1+t$ this gives
\[
 J_\sigma(\rho)-J_\sigma(\rho')\le
 t[J_\sigma(\omega_+)-J_\sigma(\omega_-)]+(1+t)h_2(t/(1+t))\le f_L(t).
\]
Exchange the states for the other direction. The entropy bounds give the same modulus. Reduction contracts trace distance, and $f_L$ is increasing and concave, as seen by writing its second term as $(1+t)\log(1+t)-t\log t$. Add the two estimates with $\sigma=Y_{AB}$.
\end{proof}

\begin{lem}[Whole-output error]\label{output}
Suppose a protocol on $\psi$ has output $\Omega$ of dimension $L$ with squared fidelity $\bra\varphi\Omega\ket\varphi\ge1-\eps$ to a pure target, $0\le\eps\le1$. For every untouched $Y$,
\begin{equation}\label{budget}
 \Delta_Y\cf(\varphi)\le\Delta_Y\cf(\psi)+2f_L(\sqrt\eps)
\end{equation}
under LOCC. An extra pure input $\chi$ adds at most $\cf(\chi)$ on the right. For $Z$ replace $2f_L$ by $f_L$ and $\cf(\chi)$ by $Z(\chi)$.
\end{lem}
\begin{proof}
\emph{Finite rounds and discards.}
First take a finite LOCC protocol. Refine each local operation into individual Kraus outcomes, using the original outcome for subsequent decisions. A pure input then remains pure along each refined branch. Before throwing away a local register, measure it in an orthonormal basis. Summing the resulting rank-one branches implements the partial trace. Thus the designated output is exactly $\Omega=\sum_j w_j\proj{\varphi_j}$, with all $\varphi_j$ in the target space of dimension $L$.

\emph{One error bound for all spectators.}
Run this refinement with $Y$ untouched. Each child still factors from $Y$. Apply Lemma~\ref{mon} at every node, multiply by the probability of reaching that node and sum. Intermediate values cancel. Subtracting $\cf(Y)$ gives
\[
 \sum_j w_j\Delta_Y\cf(\varphi_j)\le\Delta_Y\cf(\psi).
\]
Write $t_j$ for the trace distance from $\varphi_j$ to $\varphi$. For pure states,
\[
 \left(\sum_j w_jt_j\right)^2\le\sum_j w_jt_j^2
 =\sum_j w_j(1-|\langle\varphi|\varphi_j\rangle|^2)
 =1-\bra\varphi\Omega\ket\varphi\le\eps .
\]
Lemma~\ref{continuity} bounds the shortfall in the average by $2\sum_j w_j f_L(t_j)\le2f_L(\sqrt\eps)$ by concavity. Both estimates are uniform in $Y$. By subadditivity, $\Delta_Y\cf(\psi\otimes\chi)\le\Delta_Y\cf(\psi)+\cf(\chi)$. The argument for $Z$ uses its smaller modulus.

\emph{Closure.}
For a limit protocol take a finite approximation within trace distance $\delta$ on the designated registers. Testing the target projector raises the squared infidelity by at most $\delta$. The same approximation works for every $Y$, since tensoring with $Y$ preserves trace distance. Use the preceding estimate with $\min(1,\eps+\delta)$ and let $\delta\downarrow0$ at fixed $L$. Vanishing squared infidelity and vanishing trace distance to a pure state are equivalent~\cite[Theorem~1]{fvdg}.
\end{proof}

\paragraph{Quantum messages.}
For a budget of $q_{\rm msg}$ qubits, supply that many GHZ states. When a link is requested, the third party measures one GHZ qubit in the $\ket{\pm}$ basis. A phase correction leaves a Bell pair on the chosen link. Teleportation~\cite{teleport} simulates the next qubit, including its correlations with the other registers. The link may depend on earlier outcomes. Unused states can be discarded. Each GHZ costs one by~\eqref{inc}, so the penalty in~\eqref{budget} is at most
\[
 2 f_L(\sqrt\eps)+q_{\rm msg}=o(n)
 \quad\text{if }\log L=O(n),\quad\eps\to0,\quad q_{\rm msg}=o(n).
\]
The estimate is uniform even for spectators of superexponential dimension.

%% file: cost.tex
\section{Comparison by Schatten norms}\label{sec:cost}

Fix $1<p<2$. Write $\ket M=\sum_{ij}M_{ij}\ket i_A\ket j_B$ for the vector of a possibly rectangular matrix. The cost of this unnormalized vector will be the square of its Schatten norm $\|M\|_p=(\tr|M|^p)^{1/p}$. Define
\begin{equation}\label{cost}
 \cost(T)=\inf_{T=\sum_j\proj{M_j}}\sum_j\|M_j\|_p^2,\qquad
 \cB_p=\{T\ge0:\cost(T)\le1\}.
\end{equation}
Only finite decompositions are needed. Use $W_p,F_p$ for $\cut,\cf$ in~\eqref{generic} with this set.

On states, $\cost$ is a transform of the R\'enyi entanglement of formation $E^F_q$ of \mbox{Seshadreesan}, Berta and Wilde~\cite[Definition~11 and Proposition~12, Eqs.~(4.37)--(4.38)]{sbw}. In bits, for $q=p/2$,
\[
 \log\cost(\rho)=\frac{1-q}{q}\,E^F_q(\rho).
\]
Indeed, writing $M_j=\sqrt{w_j}N_j$ with $\|N_j\|_2=1$ gives $\|M_j\|_p^2=w_j(\tr[(N_jN_j^*)^q])^{1/q}$, the summand inside their logarithm. The minimization of relative entropy over $\cB_p$ in~\eqref{generic} is a separate step.

\begin{lem}\label{ballp}
The set $\cB_p$ satisfies the requirements of Section~\ref{sec:comparison}. In particular, for positive $T,T'$ and a local instrument on either side,
\begin{equation}\label{submult}
 \cost(T\otimes T')\le\cost(T)\cost(T'),\qquad
 \sum_j\cost(\Lambda_jT)\le\cost(T).
\end{equation}
\end{lem}
\begin{proof}
The ball is the convex hull of zero and the operators $\proj M/\|M\|_p^2$ with $\|M\|_2=1$. Indeed the costs in a decomposition are the convex weights, with unused weight assigned to zero. Conversely each such mixture gives a decomposition of cost at most one. If $\cost(T)\le1$, then $T/(1+\delta)$ belongs to the hull for every $\delta>0$. Compactness of the hull gives membership at $\delta=0$. Scaling and concatenating decompositions show that $\cost$ is homogeneous and subadditive. Since $\|M\|_p\ge\|M\|_2$, we have $\cost(T)\ge\tr T$, with equality on separable operators by product decompositions. Multiplicativity of Schatten norms on tensor products gives the submultiplicativity in~\eqref{submult}.

For the instrument inequality put $q=p/2<1$. For positive matrices $Q_j$,
\[
 \sum_j(\tr Q_j^q)^{1/q}\le
 \left(\tr\left(\sum_j Q_j\right)^q\right)^{1/q}.
\]
In an eigenbasis of the sum, replacing each $Q_j$ by its diagonal cannot decrease the left side by scalar concavity applied to its spectral decomposition. For nonnegative diagonal vectors $z_j$ normalize the nonzero ones by their $\ell_q$ sizes $b_j'$. Concavity of $x^q$ applied coordinatewise to the average of $z_j/b_j'$ with weights $b_j'/\sum_l b_l'$ gives $\|\sum_j z_j\|_{\ell_q}\ge\sum_j b_j'$.

For Kraus operators $T_j^{\rm loc}$ at $A$ take $Q_j=M^*(T_j^{\rm loc})^* T_j^{\rm loc}M$. Their sum is $M^*M$, hence $\sum_j\|T_j^{\rm loc} M\|_p^2\le\|M\|_p^2$. At $B$ transpose $M$ and apply the same proof. Sum over a decomposition, group outcomes by subadditivity and take the infimum. Thus $\omega_j=\cost(\Lambda_jT)$ works in~\eqref{flag}, including under local partial traces.
\end{proof}

\subsection{Matching two scalar bounds}

The $AB$ marginal of $X_d$ is $\rho_d=\sum_\pm\lambda_\pm\proj{\Phi_\pm}$. We seek a comparison operator diagonal in the same basis and weights that prove its optimality. There is a unique $r\in(0,1)$ with
\begin{equation}\label{stationary}
 d=d_p(r),\qquad d_p(s)=\frac{s+s^{p-1}}{1+s^p}.
\end{equation}
Indeed $(u+v)/(1+uv)$ increases strictly in either variable on the open unit square. Use $u=s,v=s^{p-1}$ and the endpoint values zero and one.

\begin{lem}[Two Bell directions]\label{scalar}
Put
\begin{equation}\label{weights}
 \tau_\pm=\frac{(1\pm r)^2}{2(1+r^p)^{2/p}},\qquad
 c_p=(1+r^p)^{2/p-1},\qquad y_\pm=c_p\frac{1\pm r^{p-1}}{1\pm r}.
\end{equation}
Then $\tau_\pm y_\pm=\lambda_\pm$ and $\sum_\pm\tau_\pm\proj{\Phi_\pm}\in\cB_p$. The matrix $H$ with eigenvalues $y_\pm$ in the directions $(1,\pm1)^{\mathsf T}/\sqrt2$ satisfies
\begin{equation}\label{H}
 H=\begin{pmatrix}a&b\\b&a\end{pmatrix},\qquad
 a=c_p\frac{1-r^p}{1-r^2},\quad b=c_p\frac{r^{p-1}-r}{1-r^2},
 \qquad z^*Hz\le\|z\|_{\ell_p}^2\quad(z\in\mathbb C^2).
\end{equation}
\end{lem}
\begin{proof}
The product identity follows from~\eqref{stationary}. Average the outer products of
\[
 \frac{\ket{00}+r\ket{11}}{(1+r^p)^{1/p}},\qquad
 \frac{r\ket{00}+\ket{11}}{(1+r^p)^{1/p}} .
\]
Each has cost one. The average has eigenvalues $\tau_\pm$ on the two Bell directions and vanishes on their complement.

The entries in~\eqref{H} are the half-sum and half-difference of the eigenvalues. Since $a>b>0$, replacing the coordinates by their absolute values can only increase the quadratic form. Order them and use homogeneity to reduce the desired bound to
\[
 \mathcal Q_p(s):=\frac{a(1+s^2)+2bs}{(1+s^p)^{2/p}}\le1,\qquad 0\le s\le1.
\]
On $(0,1)$ the derivative has the sign of $b(1-s^p)-a(s^{p-1}-s)$. The ratio
\[
 \frac{s^{p-1}-s}{1-s^p}=
 \frac{\sinh((2-p)u/2)}{\sinh(pu/2)},\qquad s=e^{-u},
\]
increases strictly with $s$. Indeed its logarithmic derivative in $u$ is negative because $v\coth v$ increases for $v>0$, by $\sinh(2v)>2v$. The ratio is $b/a$ at $s=r$. Thus $\mathcal Q_p$ has its maximum there. The identity $H(1,r)^{\mathsf T}=c_p(1,r^{p-1})^{\mathsf T}$ gives $\mathcal Q_p(r)=1$.
\end{proof}

The same scalar maximization occurs in~\cite[Eqs.~(S146)--(S155)]{gwq}, with $\nu=p$, $z=r$ and $\lambda=y_-/y_+$.

%% file: evaluation.tex
\section{Exact evaluation with an arbitrary spectator}\label{sec:eval}

The upper bound on $W_p(\rho_d)$ follows by inserting the comparison operator of Lemma~\ref{scalar}. For the matching lower bound we must allow a comparison operator that correlates $AB$ with an arbitrary second pair of systems $A'B'$.

\begin{lem}[Weighted compression]\label{compression}
For $T\ge0$ across $AA':BB'$ put $T_\pm=\bra{\Phi_\pm}T\ket{\Phi_\pm}$ on $A'B'$. Then
\begin{equation}\label{compress}
 \cost(y_+T_++y_-T_-)\le\cost(T).
\end{equation}
\end{lem}
\begin{proof}
For one vector in a decomposition of $T$, index its four matrix blocks $M_{ij}$ by the qubits at $A$ and $B$. The two compressions give coefficient matrices $(M_{00}\pm M_{11})/\sqrt2$. Write $R=H^{1/2}$ and $M_j^\sharp=\sum_{i=0}^1 R_{ji}M_{ii}$ for $j=0,1$. Then
\[
 \sum_{j=0}^1\proj{M_j^\sharp}=
 \sum_{i,l=0}^1 H_{il}\ket{M_{ii}}\bra{M_{ll}}
 =\sum_\pm \frac{y_\pm}{2}\proj{M_{00}\pm M_{11}}.
\]
The diagonal entries of $R$ are $(\sqrt{y_+}+\sqrt{y_-})/2$ and its off-diagonal entries are $(\sqrt{y_+}-\sqrt{y_-})/2$. All are nonnegative. Hence for $z_i=\|M_{ii}\|_p$ the triangle inequality and~\eqref{H} imply
\begin{align*}
 \sum_j\|M_j^\sharp\|_p^2
 &\le\|Rz\|_2^2=z^*Hz\le(z_0^p+z_1^p)^{2/p}\\
 &=\|\operatorname{diag}(M_{00},M_{11})\|_p^2\le\|M\|_p^2 .
\end{align*}
The block diagonal is the average of $M$ and the result of flipping the signs of its second block row and second block column simultaneously. These are unitary operations on the two sides even for rectangular matrices. Sum over the decomposition and take the infimum.
\end{proof}

\begin{prop}[Exact increment]\label{exact}
For every bipartite state $\sigma$ and every pure triple $Y$,
\begin{align}
 W_p(\rho_d\otimes\sigma)&=W_p(\sigma)+\sum_\pm\lambda_\pm\log y_\pm,\label{exactW}\\
 \Delta_Y F_p(X_d)&=A_d(p):=-\sum_\pm\lambda_\pm\log\tau_\pm \notag\\
 &=1+\frac2p\log(1+r^p)-(1+d)\log(1+r)-(1-d)\log(1-r).\label{profile}
\end{align}
\end{prop}
\begin{proof}
Tensoring the comparison operator of Lemma~\ref{scalar} with a candidate for $\sigma$ gives the upper bound in~\eqref{exactW}, since $\lambda_\pm/\tau_\pm=y_\pm$. For the lower bound take any feasible $T$. Measure $AB$ in the two Bell directions and their orthogonal complement, retaining $A'B'$. This joint measurement is used only for data processing. The complement has zero input probability. For finite input divergence each $T_\pm$ supports $\sigma$, so
\begin{align*}
 \D{\rho_d\otimes\sigma}{T}
 &\ge\sum_\pm\lambda_\pm[\log\lambda_\pm+\D{\sigma}{T_\pm}]\\
 &=\sum_\pm\lambda_\pm\log y_\pm
   +\sum_\pm\lambda_\pm\D{\sigma}{y_\pm T_\pm/\lambda_\pm}\\
 &\ge\sum_\pm\lambda_\pm\log y_\pm+\D{\sigma}{y_+T_++y_-T_-}\\
 &\ge\sum_\pm\lambda_\pm\log y_\pm+W_p(\sigma).
\end{align*}
The last two steps use convexity in the positive second argument and Lemma~\ref{compression}. Adding $Z(X_d)=h_2(\lambda_+)$ proves~\eqref{profile}.
\end{proof}

To compare with Gu, Wang and Qiu, put $u=(1-d)/2$ and $s=2/p-1$.
We write $u$ for their Bell-phase probability $p$. Their
Eqs.~(S147), (S155), (S156) and (S165)~\cite{gwq} give
$\lambda=y_-/y_+$ and $\ell_\lambda^2=1/y_+$, hence
\[
 b_u(s)=u\log\lambda-2\log\ell_\lambda
       =\sum_\pm\lambda_\pm\log y_\pm=W_p(\rho_d),
 \qquad A_d(p)=h_2(u)+b_u(s).
\]
Thus the two calculations give the same values on this family.
Equation~\eqref{exactW} gives the increment of $W_p$ with
an arbitrary spectator already at one copy.

For example, $p=3/2$ and $r=1/4$ give $d=2/3$ and
$A_{2/3}(3/2)=1+\frac13\log(3^7/5^5)$. The same value is added to $F_p$ whether $X_{2/3}$ is alone or accompanied by an arbitrarily large state.

%% file: counting.tex
\section{Independent curves and the finite-list bound}\label{sec:count}

\begin{lem}[Integral bounds]\label{integral}
Set $\xi=d^{1/(p-1)}$ and $I_p=(p-1)d\xi/p$. Then $A_d(p)<1$ and
\begin{equation}\label{sandwich}
 I_p-\frac{\xi^2}{2(1-\xi^2)}
 \le\frac{\ln2}{2}(1-A_d(p))\le\frac{I_p}{1-\xi^2}.
\end{equation}
In particular, for each fixed $0<d<1$ as $p\downarrow1$,
\begin{equation}\label{deficit}
 1-A_d(p)\sim\frac{2(p-1)}{p\ln2}\,d^{\,p/(p-1)} .
\end{equation}
\end{lem}
\begin{proof}
Replace $r$ by a free variable $s$ on the last line of~\eqref{profile}. The expression starts at one and has derivative $2(d_p(s)-d)/((1-s^2)\ln2)$. Its minimum occurs at $r$. Therefore
\[
 \frac{\ln2}{2}(1-A_d(p))
 =\max_{0\le v<1}\int_0^v\frac{d-d_p(s)}{1-s^2}\,\dif s>0.
\]
The integrand is positive up to $r$. Since
\[
 0\le d_p(s)-s^{p-1}=\frac{s(1-s^{2p-2})}{1+s^p}\le s,
\]
we have $r\le\xi$ and $\int_0^\xi(d-s^{p-1})\,\dif s=I_p$. For the upper bound integrate to $r$, replace the numerator by $d-s^{p-1}$, and bound the reciprocal denominator by $(1-\xi^2)^{-1}$. For the lower bound evaluate at $v=\xi$. The nonnegative term $d-s^{p-1}$ contributes at least $I_p$, and the negative term costs at most $\int_0^\xi s\,\dif s/(1-\xi^2)$. This proves~\eqref{sandwich}. Since $\xi/(p-1)\to0$, the subtracted error is $o(I_p)$.
\end{proof}

\begin{cor}\label{indepX}
The $A_d$ are linearly independent, as are the deficits $1-A_d$.
\end{cor}
\begin{proof}
Suppose $\sum_j a_j' A_{d_j}=0$ for finitely many distinct overlaps. Letting $p\downarrow1$ gives $\sum_j a_j'=0$, so the same relation holds for the deficits. In any nonzero relation among deficits divide by the deficit of the largest overlap with nonzero coefficient. By~\eqref{deficit} every smaller one gives a ratio tending to zero. The remaining coefficient must vanish.
\end{proof}

Under the same change of variables, \eqref{deficit} agrees with~\cite[Eq.~(S172)]{gwq}. The same separation of decay rates enters the counting argument there.

\subsection{Averaging over the proposed list}

Adding $X_d$ has the same cost for every spectator. For a generator the cost may depend on which other generators are present. Average over a box of multiplicities. Adding a fixed product changes the box only near its boundary. This is the finite counterpart of averaging translated differences in Badora, Ger and P\'ales~\cite[proof of Theorem~5, p.~329]{bgp}.

\begin{lem}[Finite boxes]\label{boxes}
Fix $p$ and a list of length $k$. For $N\ge1$ put
\[
 M_N(\psi)=\frac1{N^k}\sum_{\ac\in\{0,\ldots,N-1\}^k}
     \Delta_{G(\ac)}F_p(\psi),\qquad
 \mathbf v_N=(M_N(g_i))_{i=1}^k .
\]
There is a single subsequence $N_j$ such that for every fixed count vector $\bc$,
\[
 \lim_{j\to\infty}\mathbf v_{N_j}=\mathbf v(p),\qquad
 \lim_{j\to\infty} M_{N_j}(G(\bc))=\bc\cdot\mathbf v(p).
\]
\end{lem}
\begin{proof}
By~\eqref{inc} each generator increment lies in $[0,C_p]$, where \mbox{$C_p=\max(\{0\}\cup\{F_p(g_i)\}_i)$}. Choose a convergent subsequence of $\mathbf v_N$ before fixing $\bc$. One unit shift of a box average cancels all but two faces. Translating by $\mathbf h\ge0$ therefore costs at most $2C_p\|\mathbf h\|_1/N$ for any single-generator increment.

Add the $s=\|\bc\|_1$ generators in any order. In the telescoping sum the $a$th increment sees a translation by the $a-1$ preceding copies. Thus
\[
 |M_N(G(\bc))-\bc\cdot\mathbf v_N|
 \le \frac{2C_p}{N}\sum_{a=1}^s(a-1)=\frac{C_p s(s-1)}N
 \xrightarrow[N\to\infty]{\bc\ {\rm fixed}}0 .
\]
The estimate holds for every $\bc$ on the chosen subsequence.
\end{proof}

\begin{proof}[Proof of Theorem~\ref{thma}]\label{proofA}
Choose one exchange for each generated target independently of $p$. Now fix $p$ and use the same subsequence for all targets. Proposition~\ref{exact} gives, for every $N,n,\bc$,
\[
 M_N(X_d^{\otimes n}\otimes G(\bc))=nA_d(p)+M_N(G(\bc)).
\]
Let $L_n$ be the total output dimension on the forward leg, $\eps_n$ its squared infidelity and $q_n$ its qubit budget. Put $\mathcal E_n=2f_{L_n}(\sqrt{\eps_n})+q_n$ and use primes for the reverse leg. Lemma~\ref{output} holds for each spectator in the box with this same penalty. Averaging and taking the box limit at fixed protocol blocks gives
\begin{align*}
 (\ac_n-\bc_n)\cdot\mathbf v(p)
 &=\lim_{j\to\infty}\big[M_{N_j}(G(\ac_n))-M_{N_j}(G(\bc_n))\big]
 \le nA_d(p)+\mathcal E_n,\\
 (\ac'_m-\bc'_m)\cdot\mathbf v(p)
 &=\lim_{j\to\infty}\big[M_{N_j}(G(\ac'_m))-M_{N_j}(G(\bc'_m))\big]
 \ge mA_d(p)-\mathcal E'_m .
\end{align*}
The gross counts are at most linear and every generator has fixed dimensions. Hence $\log L_n=O(n)$ and $\log L'_m=O(m)$, so $\mathcal E_n/n$ and $\mathcal E'_m/m$ vanish. Only now take the two protocol limits,
\[
 \lim_{n\to\infty}\frac{\ac_n-\bc_n}{n}\cdot\mathbf v(p)
 \le A_d(p)\le
 \lim_{m\to\infty}\frac{\ac'_m-\bc'_m}{m}\cdot\mathbf v(p).
\]
Both extremes agree by~\eqref{twolegs}. Thus
\begin{equation}\label{balanceX}
 A_d(p)=\net\cdot\mathbf v(p).
\end{equation}
For $k+1$ distinct generated overlaps the net vectors in $\mathbb R^k$ would satisfy a nontrivial linear relation. Its coefficients are independent of $p$, so~\eqref{balanceX} transfers it to the curves for every $p$, contradicting Corollary~\ref{indepX}.
\end{proof}

\paragraph{Size of a repertoire.}\label{continuum}
With fixed finite support per target the minimum is the continuum, as in ordinary generation~\cite[Sec.~S4.3]{gwq}. An infinite repertoire has as many finite subsets as elements. Each finite subset covers only finitely many overlaps. Covering $(0,1)$ therefore requires at least continuum cardinality, attained by taking all pure three-qubit states.

%% file: additivity.tex
\section{Additive measures and the Bell links}\label{sec:add}

The finite-list proof chose its spectators from the proposed list. To obtain a function on all pure triples, let the list grow through a dense sequence. The uniform continuity proved in Section~\ref{sec:comparison} makes this passage possible.

\begin{proof}[Proof of Theorem~\ref{thmb}]\label{proofB}
We give the limit argument for any $\cf$ satisfying Section~\ref{sec:comparison}, and then specialize to $F_p$. This will also allow a different choice of spectators in Section~\ref{sec:signed}. Use standard coordinate spaces and identify pure triples up to local unitaries. Tensor product respects the identification because products of local unitaries are local. Reordering or regrouping registers inside each laboratory gives local unitaries, so the product is commutative and associative on these classes. By Lemma~\ref{mon} local unitaries preserve $\cf$ in both directions.

\par\medskip\noindent\emph{A common subsequence.}
Enumerate the normalized nonzero vectors with Gaussian integer coordinates over all finite formats as $\zeta_1,\zeta_2,\ldots$. Clearing denominators of rational approximations proves density in each format. Let $T_N(\psi)$ be the mean of $\Delta_Y\cf(\psi)$ over the box in Lemma~\ref{boxes} with side $N$ and list $\zeta_1,\ldots,\zeta_N$. We may also tensor each spectator with an independent pure triple drawn from any finite distribution depending on $N$. For Theorem~\ref{thmb} take this extra factor trivial.

By~\eqref{inc} the averages lie in $[Z(\psi),\cf(\psi)]$. Thin the sequence successively for convergence on each $\zeta_i$, then take the $j$th index of the $j$th nested subsequence. The resulting $N_j$ give convergence on the whole dense set. For $\psi$ in total dimension $L$ and $\delta>0$, choose $\zeta_i$ in the same format at distance $t$ with $2f_L(t)<\delta/3$. By Lemma~\ref{continuity},
\[
 |T_{N_j}(\psi)-T_{N_k}(\psi)|
 \le 2f_L(t)+|T_{N_j}(\zeta_i)-T_{N_k}(\zeta_i)|+2f_L(t)<\delta
\]
for all sufficiently large $j,k$. Thus the same subsequence works for every triple. Put
\begin{equation}\label{measure}
 E(\psi)=\lim_{j\to\infty}T_{N_j}(\psi),\qquad Z(\psi)\le E(\psi)\le\cf(\psi).
\end{equation}

\par\medskip\noindent\emph{Additivity and continuity.}
The identity
\[
 \Delta_Y\cf(\psi\otimes\varphi)
 =\Delta_{\varphi\otimes Y}\cf(\psi)+\Delta_Y\cf(\varphi)
\]
reduces additivity for $\varphi=\zeta_i$ to one unit shift of coordinate $i$. For $N\ge i$ this costs at most $2\cf(\psi)/N$, independently of all other coordinates and any extra factor. Pass to the limit, then approximate $\varphi$ within its own format. Tensoring with $\psi$ preserves trace distance, so the modulus from Lemma~\ref{continuity} on the two fixed spaces gives full additivity. The same modulus gives asymptotic continuity, since
\[
 \frac{2f_L(t)}{1+\log L}\le 2t+2(1+t)h_2(t/(1+t))\longrightarrow0
 \quad(t\to0)
\]
uniformly in $L$.

\par\medskip\noindent\emph{Adaptive instruments.}
At any node of a finite LOCC tree, apply Lemma~\ref{mon} to its state tensored with $Y$. Subtract $\cf(Y)$ and average over the same spectators on both sides. Thus $T_N$ at the node dominates the conditional mean at its children. The children may have different formats. Refining local operations and discards as in Lemma~\ref{output} keeps every node pure. If a reported outcome is pure, every refinement of positive weight gives that same pure output. Iterating conditional expectation from the leaves to the root gives
\[
 T_N(\psi)\ge\sum_j w_j T_N(\varphi_j).
\]
For finitely many leaves take the common subsequence limit term by term.

For a limit instrument retain a finite classical flag. Write $\Omega_j$ for the subnormalized output of a finite approximation at flag $j$, with the corresponding format fixed by $j$. If the ideal outputs are pure, $\tr\Omega_j\to w_j$ and $\sum_j\bra{\varphi_j}\Omega_j\ket{\varphi_j}\to1$. Refine within each flag. The mean squared distance of refined outputs to the corresponding $\varphi_j$ is $1-\sum_j\bra{\varphi_j}\Omega_j\ket{\varphi_j}$ by linearity. With $L$ the largest output dimension, concavity of $2f_L$ bounds the mean change in $E$ by a quantity tending to zero. Finite-protocol monotonicity therefore gives $E(\psi)\ge\sum_j w_j E(\varphi_j)$.

For general outcomes first retain any finite collection of formats. In each retained format partition its pure states into finitely many measurable cells of diameter at most $\delta$. Request the cell as flag and replace all other formats by one fixed product output. The squared distance to a representative in each cell averages at most $\delta^2$ in the limit. The preceding approximation and the replacement of representatives by the actual outputs together cost at most $4f_L(\delta)$, using the largest retained dimension. Let $\delta\downarrow0$, then exhaust the countably many formats. Nonnegativity in~\eqref{measure} and monotone convergence give the full expectation inequality.

Finally~\eqref{inc} gives $E(\GHZ)=1$, so $E\in\Tests$. Take $\cf=F_p$ and denote the resulting test by $E_p$. Proposition~\ref{exact} fixes $E_p(X_d)=A_d(p)$ for every choice of subsequence. Corollary~\ref{indepX} gives linear independence.
\end{proof}

The subsequence need not be unique. We have no convergence rate or uniqueness result for the test on general triples. A constant increment fixes the value for every choice. In particular, $E_p=Z$ on triples with separable $AB$ marginal by~\eqref{inc}.

\begin{cor}\label{rank}
The restrictions of the $E_p$ to three-qubit states have infinite-dimensional span.
\end{cor}
\begin{proof}
On any $l$ distinct overlaps the vectors $(E_p(X_{d_j}))_{j=1}^l$ span $\mathbb R^l$. A nonzero annihilator would contradict Corollary~\ref{indepX}.
\end{proof}

\par\medskip\noindent\emph{The span of all tests.}
It follows immediately that $\Tests$ has infinite-dimensional linear span. This conclusion already holds on the three-qubit family. For the particular states $\Psi_D$, ruling out exchanges with a fixed list requires information about their own evaluations. Section~\ref{sec:signed} gives that stronger separation.

\begin{cor}[Vrana's Bell-pair question]\label{bells}
For every $1<p<2$,
\begin{equation}\label{bellsum}
 E_p(\EPR_{AB})+E_p(\EPR_{BC})+E_p(\EPR_{AC})
 =\left(\frac2p-1\right)+1+1=1+\frac2p>2.
\end{equation}
Thus $E_p$ meets Vrana's criterion~\cite[p.~16]{vdual} and lies outside the span of marginal entropies.
\end{cor}
\begin{proof}
The Bell pairs on $AC$ and $BC$ have value one for $E_p$ by~\eqref{inc}. For the pair on $AB$ take $d\uparrow1$ at fixed $p$. Then $r\uparrow1$, $y_+\to2^{2/p-1}$ and $y_-\to(p-1)2^{2/p-1}$. Equations~\eqref{exactW}--\eqref{profile} and continuity give $E_p(\EPR_{AB})=2/p-1$. Product ancillas can be added or discarded locally. Each marginal entropy sums to two over the three links and equals one on GHZ. Every linear combination normalized on GHZ must therefore sum to two.
\end{proof}

The intercept in~\cite[Eqs.~(S259), (S311)--(S312)]{gwq} has the same three Bell values at $s=2/p-1$. Here Theorem~\ref{thmb} gives full additivity on all pure triples.

\begin{lem}[Balance for all additive tests]\label{linear}
Write $e_\psi(E)=E(\psi)$. Every exchange~\eqref{twolegs} implies
\[
 e_\psi=\sum_i z_i e_{g_i}\quad\text{on }\Tests.
\]
\end{lem}
\begin{proof}
Fix $E\in\Tests$. Product states are locally interconvertible and have value zero by additivity. Local discard followed by product preparation shows $E\ge0$. Any pure triple of total dimension $L$ can be prepared at one site and distributed by teleportation using at most $\log L+2$ GHZ states, allowing for ceilings. This bounds its value for every $E$.

Let $\omega_E$ be a modulus of uniform continuity for $E/(1+\log L)$. For output branches as in Lemma~\ref{output}, Markov's inequality gives
\[
 \sum_{j:t_j>\eps^{1/4}} w_j\le\eps^{-1/4}\sum_j w_j t_j\le\eps^{1/4}
\]
when $\eps>0$. On the remaining branches the deviation is at most $(1+\log L)\omega_E(\eps^{1/4})$. On the exceptional ones nonnegativity bounds the shortfall by the preparation cost. Thus with $q_{\rm msg}$ qubits teleported,
\[
 E(\varphi)-E(\text{input})\le q_{\rm msg}
 +(1+\log L)\omega_E(\eps^{1/4})+\eps^{1/4}(\log L+2).
\]
At zero error average monotonicity suffices for finite protocols. For limits, take finite approximations with additional trace error tending to zero along the block sequence. The log output dimensions are at most linear by the gross count bounds. Hence the penalty on each leg is sublinear. By additivity, division by the block sizes and passage to the net limits give
\[
 \sum_i z_i E(g_i)\le E(\psi)\le\sum_i z_i E(g_i).\qedhere
\]
\end{proof}

This is the application Vrana proposed~\cite[p.~16]{vdual}. In any reversible exchange of two GHZ states for Bell pairs, the three cut entropies force one pair per link. Yet~\eqref{bellsum} values that product above $E_p(\GHZ^{\otimes2})=2$. Lemma~\ref{linear} thus reproves the inequivalence of Linden, Popescu, Schumacher and Westmoreland~\cite[discussion following Eq.~(22)]{lpsw}.

\begin{cor}[Swap symmetry]\label{symmetry}
The three Bell links together with any additional generators, each invariant up to local unitaries under the swap $\pi$ of $B,C$, admit no exchange~\eqref{twolegs} for any $X_d$. This includes the list with GHZ and W.
\end{cor}
\begin{proof}
Apply Lemma~\ref{linear} to $E_p$ and to $E_p\circ\pi$, which also belongs to $\Tests$. Subtract the balances and put $J_p^\pi(\psi)=E_p(\psi)-E_p(\pi\psi)$. Symmetric resources contribute zero. The $AC$ marginal of $X_d$ is a mixture of two products by~\eqref{stateX}, and $S_B=1$, so~\eqref{inc} gives $J_p^\pi(X_d)=A_d(p)-1$.

By Corollary~\ref{bells}, on the links $AB,AC,BC$ respectively the differences are
\[
 -2(p-1)/p,\qquad 2(p-1)/p,\qquad 0.
\]
By~\eqref{deficit}, $(A_d(p)-1)p/(p-1)$ tends to zero at one, yet is strictly negative throughout the interval. The required linear combination is impossible.
\end{proof}

Corollary~\ref{symmetry} excludes the proposed reversible exchange for
every $0<d<1$. Gu, Wang and Qiu~\cite[Fig.~1 and Secs.~S6.2--S6.3]{gwq}
rule out each direction separately. Put $h=h_2(\lambda_-)$.
At $1-h$ Bell pairs on $AB$ per copy, distillation yields strictly
fewer than $h$ GHZ states and formation requires strictly more than
$h$, even at fixed joint trace-distance error below one. Parts of
the full rate region remain open.

%% file: antisymmetric.tex
\section{Two bounds on antisymmetric states}\label{sec:anti}

In~\eqref{state} let $\mathsf S$ swap $A$ and $B$. Put $P_D=(I-\mathsf S)/2$ and \mbox{$\alpha_D=P_D/\binom D2$}. The summands give a Schmidt decomposition across $AB:C$, hence $(\Psi_D)_{AB}=\alpha_D$ and $Z(\Psi_D)=s_D$.

\subsection{A comparison that detects PPT entanglement}

Let $\Gamma$ be partial transpose on $B$ in a fixed basis. Use
\begin{equation}\label{ball}
 \begin{gathered}\cD=\{T\ge0:\ \exists\,\sigma\in\Sep,\quad -\sigma^\Gamma\le T^\Gamma\le\sigma^\Gamma\},\\ U(\rho)=\inf_{\sigma\in\Sep}\D{\rho}{\sigma},\quad
 V(\rho)=\inf_{T\in\cD}\D{\rho}{T}.\end{gathered}
\end{equation}
Here $U$ is the relative entropy of entanglement~\cite[Eq.~(7)]{vprk}. The set for $V$ imposes a bound of one on the minimum witness trace in the modified $\kappa$ optimization of Lami and Regula~\cite[Eq.~(16) and Eq.~(S87)]{lr}. Their separable cone is invariant under partial transpose. A separable witness of trace less than one can be completed by adding a multiple of a product state. The local tests in Section~\ref{sec:products} will show why keeping the witness separable matters.

\begin{lem}\label{uv}
Both $\Sep$ and $\cD$ satisfy Section~\ref{sec:comparison}. In particular $Z+U$ and $Z+V$, with the divergences evaluated on $AB$, obey Lemma~\ref{output}.
\end{lem}
\begin{proof}
For $\Sep$ tensor products and normalized local branches preserve separability. The set $\cD$ is convex, contains $\Sep$, and taking traces gives $\tr T\le1$. For tensor products use
\[
 B\otimes B'\pm J\otimes J'
 =\half[(B+J)\otimes(B'\pm J')+(B-J)\otimes(B'\mp J')]\ge0
\]
when $B\ge\pm J$ and $B'\ge\pm J'$, applied to transposed witnesses and candidates. Local Kraus maps preserve the inequalities by congruence, conjugating the Kraus operator entrywise on $B$ under partial transpose. For branch $\Lambda_j$ take $\omega_j=\tr\Lambda_j(\sigma)$. Then $\tr\Lambda_j(T)\le \omega_j$, the $\omega_j$ sum to one and, when $\omega_j>0$, $\Lambda_j(T)/\omega_j$ has witness $\Lambda_j(\sigma)/\omega_j$.
\end{proof}

\subsection{A separable witness and the support test}

\begin{lem}[Separable averages]\label{sigmazero}
Set $\sigma_+=(I+\mathsf S)/[D(D+1)]$ and $\sigma_0=(\alpha_D+\sigma_+)/2$. Both are separable, and
\[
 R_D=\sigma_++2\sigma_0/D,\qquad R_D^\Gamma=|\alpha_D^\Gamma|.
\]
\end{lem}
\begin{proof}
Average a pair of equal unit vectors under a common Haar unitary to obtain $\sigma_+$. Starting instead with two orthogonal unit vectors gives $\sigma_0$. Indeed the average is scalar on the symmetric and antisymmetric sectors and the latter input has weight one half in each. Write $\Omega_D$ for the normalized maximally entangled projector. Since $\mathsf S^\Gamma=D\Omega_D$,
\begin{equation}\label{transpose}
 \alpha_D^\Gamma=\frac{I-D\Omega_D}{D(D-1)},\qquad
 \sigma_+^\Gamma=\frac{I+D\Omega_D}{D(D+1)} .
\end{equation}
The eigenvalues on $\Omega_D$ are $-1/D,1/D$, and off it they are $1/[D(D-1)],1/[D(D+1)]$. Substitution gives the identity.
\end{proof}

\begin{prop}\label{sep}
For $D\ge3$ and $n\ge1$,
\begin{equation}\label{split}
 U(\alpha_D^{\otimes n})\ge nc_0,\qquad
 V(\alpha_D^{\otimes n})\le n\log(1+2/D)\le n b_D.
\end{equation}
In fact $\tr(P_D^{\otimes n}\sigma)\le2^{-nc_0}$ for every normalized $\sigma$ separable across $A^n:B^n$.
\end{prop}
\begin{proof}
For $V$ divide $\alpha_D$ and $R_D$ by $\tr R_D=1+2/D$ and use Lemma~\ref{sigmazero}. This is the witness of Lami and Regula~\cite[Proposition~S22, Eqs.~(S151)--(S153)]{lr}. Alternatively $\alpha_D(D-1)/(D+1)$ has witness $\sigma_+$ by~\eqref{transpose}, giving $b_D$ directly.

Christandl, Schuch and Winter give the lower bound for regularized $U$~\cite[Corollary~3 and Sec.~V]{csw}, hence for $U(\alpha_D^{\otimes n})/n$ by subadditivity. We give the support estimate in operator form for later use. The support test also appears in Ac\'{\i}n et al.~\cite[Theorem~2]{avc}. Take two replicas and number the slots $A,B,A',B'$ at one position by $1,2,3,4$. Put $P_*=P_D\otimes P_D$. On its range write $J_*=P_*(13)P_*$ and let $\Pi_{\rm alt}$ be the four-slot antisymmetrizer. Then
\begin{equation}\label{swap}
 6\Pi_{\rm alt}=I+(13)(24)-4J_* .
\end{equation}
Indeed the subgroup generated by $(12),(34)$ has signed average $P_*$. Its six left cosets correspond to the six images of $\{1,2\}$. Representatives are the identity, $(13)(24)$ and the four cross swaps $(13),(14),(23),(24)$. Thus
\[
 6\Pi_{\rm alt}=[I+(13)(24)-(13)-(14)-(23)-(24)]P_* .
\]
Compress on the left. Conjugating $(13)$ by within-pair swaps gives the four cross swaps, and each conjugating sign appears twice on the range. This proves~\eqref{swap}.

Since $\Pi_{\rm alt}\ge0$ and the pair exchange is at most $I$, we have $-I\le J_*\le I/2$, hence $\|J_*+I/4\|_\infty\le3/4$. For a unit vector $\eta$ in the range of $P_D^{\otimes n}$ let $\eta_{A_J}$ denote its marginal on the $A$ slots indexed by $J$. The swap formula for purity gives
\begin{equation}\label{purity}
 (3/4)^n\ge\bra\eta^{\otimes2}(J_*+I/4)^{\otimes n}\ket\eta^{\otimes2}
 =\sum_{J\subseteq\{1,\dots,n\}}4^{-|J^c|}\tr\eta_{A_J}^2\ge\tr\eta_{A^n}^2 .
\end{equation}
The projections act trivially on the replicas, leaving swaps on $A_J$. The squared overlap with any product vector across $A^n:B^n$ is at most the largest eigenvalue of $\eta_{A^n}$, hence at most $(3/4)^{n/2}$. For a product vector with nonzero projection choose $\eta$ to be its normalized projection. This squared overlap equals the projection probability. Convexity extends the estimate to separable states. The support test accepts $\alpha_D^{\otimes n}$ with certainty, so data processing gives the lower bound for $U$.
\end{proof}

The value $\log(1+2/D)$ is also the regularized relative entropy of $\alpha_D$ to PPT states, as calculated by Audenaert et al.~\cite{aud} and recorded by Christandl, Schuch and Winter~\cite[Sec.~V]{csw}. Equation~\eqref{split} uses it as an upper bound for a different divergence.

%% file: products.tex
\section{Products of a fixed list}\label{sec:products}

Write $\rho_i^g=(g_i)_{AB}$. For each entry choose a product $\mathcal M_i$ of two local informationally complete measurements. Locally mix uniformly the computational basis with the bases obtained by replacing each pair $j<l$ in turn by $(\ket j\pm\ket l)/\sqrt2$ or $(\ket j\pm\ii\ket l)/\sqrt2$, where $\ii^2=-1$. Record the basis and outcome. The probabilities determine both parts of each off-diagonal entry and all diagonal entries. Products of the local effects span all bipartite Hermitians. With $\mathsf D_{\cl}$ denoting classical relative entropy, put
\begin{equation}\label{cert}
 u_i=U(\rho_i^g),\quad
 v_i=\min_{\sigma\in\Sep}\Dc{\mathcal M_i\rho_i^g}{\mathcal M_i\sigma},\quad
 K=\max\big(\{1\}\cup\{u_i/v_i:v_i>0\}\big).
\end{equation}
Compactness and lower semicontinuity give a minimum, finite by comparison with the maximally mixed state. Tomography gives $v_i>0$ on entangled marginals. Both values vanish on separable ones, so $u_i\le K v_i$ for all $i$.

\begin{lem}[Collective comparison]\label{collective}
Writing $\rho_{\ac}=G(\ac)_{AB}$, one has
\begin{equation}\label{sum}
 U(\rho_{\ac})\le\sum_i a_i u_i\le K\sum_i a_i v_i\le K V(\rho_{\ac}).
\end{equation}
\end{lem}
\begin{proof}
Subadditivity proves the first inequality. To prove the last we adapt the conditioning argument of Piani~\cite[Theorem~1 and Remark~1]{piani}. Enumerate the slots as $i_1,\ldots,i_{\ell_{\rm tot}}$, including repetitions. Take a feasible $T$ with global witness $\sigma$ separable between the two laboratories. Measure each slot by its designated measurement. Denote the outcome laws on $\rho_{\ac},T,\sigma$ by $\mathsf P,\mathsf R,\mathsf Q$ respectively, allowing $\mathsf R$ to have mass below one. Each joint effect $\mathsf M_z$ has positive partial transpose. Thus
\[
 \mathsf R_z=\tr (\mathsf M_z)^\Gamma T^\Gamma
 \le\tr (\mathsf M_z)^\Gamma\sigma^\Gamma=\mathsf Q_z .
\]

For a history $h$ before slot $j$ the product input has next law $\mathcal M_{i_j}\rho_{i_j}^g$. For the witness write $\sigma=\sum_l w_l\sigma_l^A\otimes\sigma_l^B$, with correlations allowed among slots inside each laboratory. Let $A_{lh},B_{lh}$ be the unnormalized residual local operators for term $l$ after history $h$. For each history of positive witness probability,
\begin{align*}
 \mathsf Q(h)&=\sum_l w_l\tr A_{lh}\tr B_{lh},\\
 \sigma_{\mid h}
 &=\sum_l\frac{w_l\tr A_{lh}\tr B_{lh}}{\mathsf Q(h)}
       \frac{A_{lh}}{\tr A_{lh}}\otimes\frac{B_{lh}}{\tr B_{lh}}\in\Sep,\\
 \mathsf Q_j(\cdot\mid h)&=\mathcal M_{i_j}\big((\sigma_{\mid h})_{\text{slot }j}\big).
\end{align*}
Omit zero weights. A history with $\mathsf P(h)>0=\mathsf Q(h)$ already gives infinite divergence. Otherwise the next marginal is separable. Data processing and the chain rule give
\begin{align}
 \D{\rho_{\ac}}{T}
 &\ge\sum_{z:\mathsf P_z>0}\mathsf P_z\log(\mathsf P_z/\mathsf R_z)
 \ge\Dc{\mathsf P}{\mathsf Q}\notag\\
 &=\sum_j\sum_{h:\mathsf P(h)>0}\mathsf P(h)
    \Dc{\mathcal M_{i_j}\rho_{i_j}^g}{\mathsf Q_j(\cdot\mid h)}
 \ge\sum_j v_{i_j}=\sum_i a_i v_i .\label{chain}
\end{align}
Take the infimum over $T$ to obtain the claim.
\end{proof}

\begin{lem}[Shared axes and separable effects]\label{shared}
For any slot measurements with separable effects, define $v_i$ by~\eqref{cert} using these measurements. Then $V(\rho_{\ac})\ge\sum_i a_i v_i$. The full chain~\eqref{sum} holds with any upper bounds on $u_i$ and nonnegative lower bounds on $v_i$ for which $u_i\le K v_i$ holds after replacement for every $i$, with finite $K\ge1$.
\end{lem}
\begin{proof}
Expand each effect as a finite sum of positive products. The joint effect still has positive partial transpose. For each history the residual operator on unmeasured slots is a sum of product terms, one for each term of the expanded history effect and each term of the witness. Normalization therefore gives a separable mixture exactly as above. Shared choices made independently for each slot and classical grouping of outcomes give effects of this form. This proves the last comparison by~\eqref{chain}. Merging all outcomes gives $v_i=0$ even for an entangled marginal, so the middle step needs its hypothesis.

For general outcomes take finite partitions. Classical divergence is the supremum over these partitions. For any $t<v_i$, the open sets of separable states with partition divergence above $t$ cover $\Sep$. A finite subcover and common refinement give one partition working for all of $\Sep$. Thus the finite bounds approach the claimed bound.
\end{proof}

\begin{figure}[ht]
\centering
\begin{tikzpicture}[x=1cm,y=1cm,font=\small]
 \fill[sea!10] (0,0)--(7,0)--(7,3.5)--cycle;
 \fill[rust!12] (0,2.4) rectangle (2.8,3.85);
 \draw[rust,thick,dashed] (0,2.4)--(2.8,2.4)--(2.8,3.85);
 \draw[sea,very thick] (0,0)--(7,3.5);
 \draw[->] (0,0)--(7.65,0) node[right] {$x=\sum_i z_i v_i$};
 \draw[->] (0,0)--(0,4.05) node[above] {$y=\sum_i z_i u_i$};
 \node[left] at (0,2.4) {$c_0$};
 \node[below] at (2.8,0) {$b_D$};
 \draw[black!55,densely dotted] (2.8,0)--(2.8,2.4);
 \node[rust,align=center] at (1.4,3.125) {required\\for $\Psi_D$};
 \node[sea,align=center] at (5.2,1.1) {allowed by\\the list};
 \node[sea,rotate=26.565,above=4pt] at (5.25,2.625) {slope $K$};
 \draw[<->,thick] (2.8,1.44)--(2.8,2.36);
 \node[left] at (2.72,1.91) {$c_0-Kb_D$};
\end{tikzpicture}
\caption{Theorem~\ref{thmc} after matching the cut entropy, with axes scaled separately. The forward conversion requires $x\le b_D$ and the reverse requires $y\ge c_0$. The list imposes $y\le Kx$, leaving a gap when $K b_D<c_0$.}\label{slope}
\end{figure}
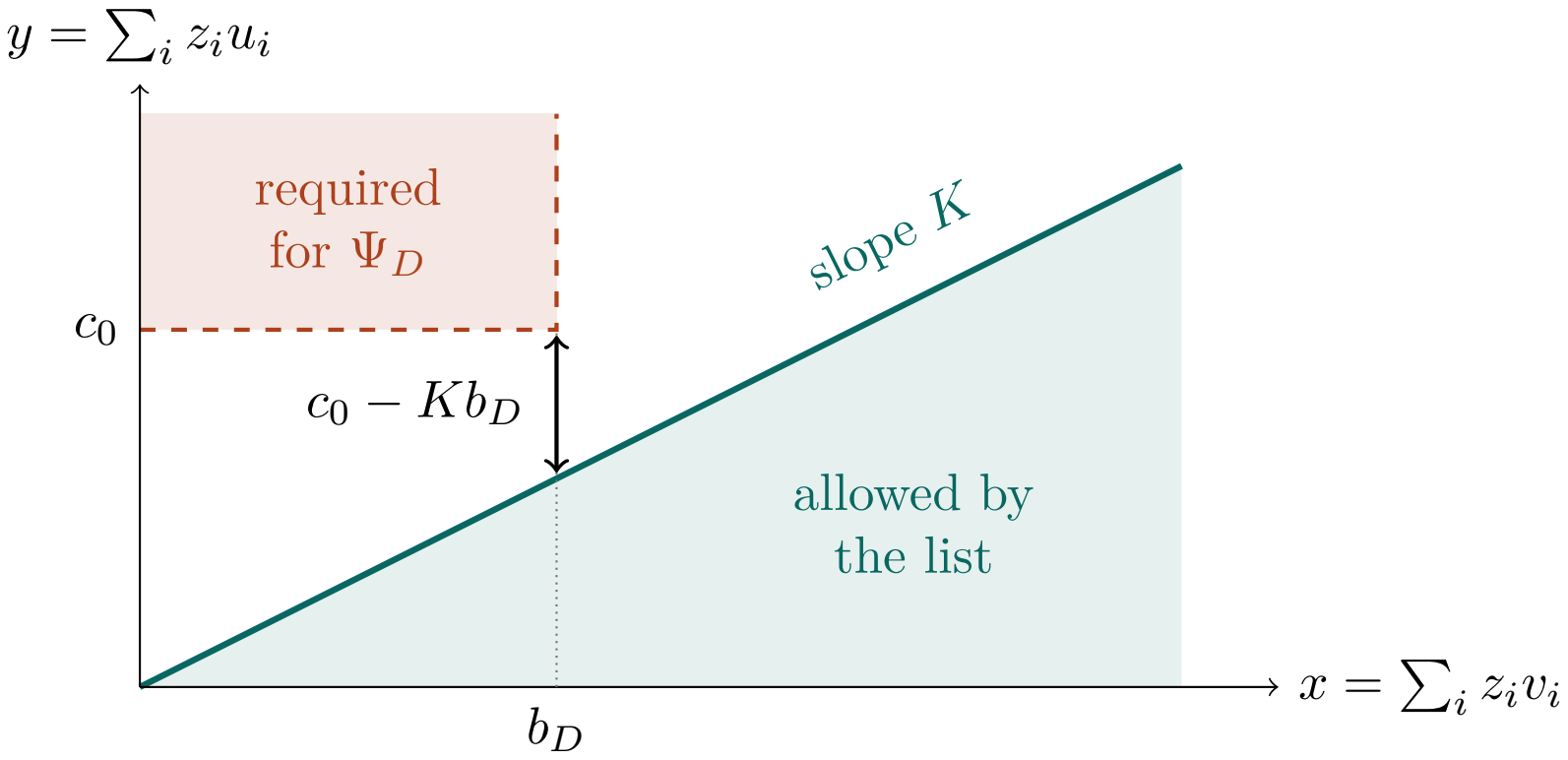

\begin{proof}[Proof of Theorem~\ref{thmc}]\label{proofC}
Apply Lemma~\ref{output} to $Z$ on each leg. Divide by each block size and take limits to get $s_D\ge\sum_i z_i Z(g_i)\ge s_D$. Repeat with $Z+V$ forward and $Z+U$ backward and cancel this common entropy. By Proposition~\ref{sep} and Lemma~\ref{collective} the outer bounds come from the reverse and forward legs respectively. The middle step uses $z_i\ge0$.
\[
 c_0\le\sum_i z_i u_i\le K\sum_i z_i v_i\le K b_D .
\]
This contradicts the stated threshold (Figure~\ref{slope}).
\end{proof}

A smaller $K$ widens this gap. For a specific list we can tailor the tests using Lemma~\ref{shared}.

\subsection{An explicit measurement for five states}
\begin{cor}\label{five}
The list $\{\EPR_{AB},\EPR_{AC},\EPR_{BC},\GHZ,\Wt\}$ fails in ordinary reversible generation of $\Psi_D$ for every $D\ge83$, even with sublinear quantum communication.
\end{cor}
\begin{proof}
Only $\EPR_{AB}$ and $\Wt$ have entangled $AB$ marginals. The other three entries have separable $AB$ marginals, so $u_i=v_i=0$ for any measurement. Let $Q$ project onto $\ket{\Phi_+}$ for the pair and onto $(\ket{01}+\ket{10})/\sqrt2$ for $\Wt$, where
$\rho_{\Wt}^g=\proj{00}/3+2Q/3$.

Measure the same uniformly chosen Pauli axis $\sigma_j$ locally. Accept the sign $e_j$ predicted by $Q$. Since $4Q=I+\sum_j e_j\sigma_j\otimes\sigma_j$, averaging $(I+e_j\sigma_j\otimes\sigma_j)/2$ gives $(I+2Q)/3$. Separable states have Bell overlap at most $1/2$ and pass with probability at most $2/3$. The pair and $\rho_{\Wt}^g$ pass with probabilities $1$ and $7/9$. Minimizing binary divergence against probabilities at most $2/3$ gives the lower bounds
\[
 v_{\EPR}=\log(3/2),\qquad
 v_{\Wt}=\tfrac79\log(7/6)+\tfrac29\log(2/3).
\]
Dephasing the pair in a Schmidt basis gives $u_{\EPR}\le1$. For $\Wt$, average two copies of the same local vector $\sqrt{2/3}\ket0+e^{\ii\phi}\sqrt{1/3}\ket1$ over the three cube roots $e^{\ii\phi}$ of unity. The separable mixture has weights $4/9,4/9,1/9$ on $\ket{00}$, the Bell vector of $Q$, and $\ket{11}$, respectively. Hence
\[
 u_{\Wt}\le\tfrac13\log(3/4)+\tfrac23\log(3/2)=\tfrac13\log(27/16)<6v_{\Wt} .
\]
The strict inequality is $27/16<(7/6)^{14}(2/3)^4$. Also $1<6v_{\EPR}$, so $K=6$ works for these Pauli tests. The proof of Theorem~\ref{thmc} uses $K$ only through the chain~\eqref{sum}, which Lemma~\ref{shared} supplies for these tests with $K=6$, so the conclusion of Theorem~\ref{thmc} holds with $K=6$. By~\eqref{split} use $\log(1+2/D)$ for $b_D$ in Theorem~\ref{thmc}. For $D\ge83$ we have $6\log(1+2/D)\le6\log(85/83)<c_0$ since $3\cdot85^{12}<4\cdot83^{12}$.
\end{proof}

%% file: rates.tex
\section{Loss on a round trip}\label{sec:rates}

\subsection{Bounding the intermediate size}

In~\eqref{trip} the intermediate counts are unrestricted. Trace out fully product entries at the first output and prepare them locally at the second input. This cannot increase either error. Let $\ell_{\rm tot}$ be the number of remaining factors. If there are any nonproduct entries in the list, put
\[
 \mu=\min_{i:\,g_i\ \mathrm{nonproduct}}\ \sum_{J=A,B,C} S((g_i)_J)>0 .
\]
The positivity follows from purity of each entry and finiteness of the list. The sum of the three cut entropies on the requested product is at least $\mu \ell_{\rm tot}$. Its log dimension is at most $\lambda_* \ell_{\rm tot}$ for a list-dependent constant $\lambda_*$. Thus, for forward squared fidelity $1-\eps_n\to1$, the cut bounds in Lemma~\ref{output} give
\[
      \mu \ell_{\rm tot}\le O(n)+3\lambda_*\sqrt{\eps_n}\,\ell_{\rm tot}+
       3(1+\sqrt{\eps_n})h_2\left(\frac{\sqrt{\eps_n}}{1+\sqrt{\eps_n}}\right).
\]
This forces $\ell_{\rm tot}=O(n)$, also true when $\ell_{\rm tot}=0$ identically. On the reverse leg the same argument with the positive cut $s_D$ gives $m=O(n)$, since the input entropy is $O(\ell_{\rm tot})+o(n)$. Consequently all subsequent continuity errors are $o(n)$. This reasoning covers communication of $o(n)$ qubits in total.

\subsection{Keeping the cut with coefficient one}

\begin{proof}[Proof of Theorem~\ref{thmd}, upper bound on recovery]\label{proofD}
Apply the reverse inequalities for $Z+U$ and $Z$ with weights $1/K$ and $1-1/K$. For $\psi_*=G(\ac(n))$, Lemma~\ref{collective} and the forward inequality for $Z+V$ give
\begin{align}
 m(s_D+c_0/K)
 &\le Z(\psi_*)+U((\psi_*)_{AB})/K+o(n)\notag\\
 &\le Z(\psi_*)+V((\psi_*)_{AB})+o(n)\le n(s_D+b_D)+o(n).\label{recover}
\end{align}
Division by $n(s_D+c_0/K)$ proves the bound. Scaling the whole sum $Z+V$ by $K$ would introduce a term $(K-1)s_D$ per input and lose the comparison.
\end{proof}

The cut alone always gives $m s_D\le Z(\psi_*)+o(n)\le n s_D+o(n)$. Thus recovery is at most one even when the displayed bound in Theorem~\ref{thmd} exceeds one. If every entry is a product state, the middle entropy vanishes and the recovery rate is zero. To see how close to one the rate can be for a list with Bell links, we now give a protocol.

\clearpage
\subsection{Splitting the pair label}

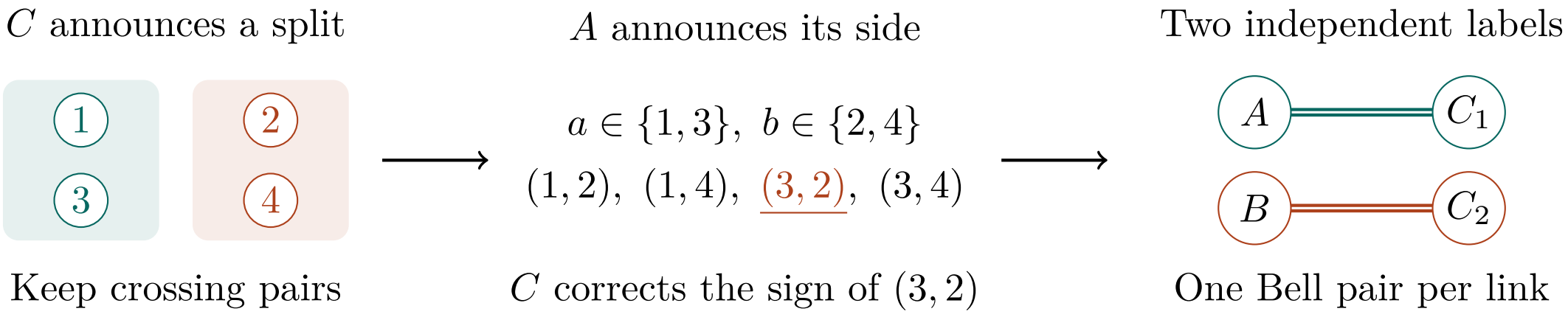
\begin{figure}[ht]
\centering
\begin{tikzpicture}[x=1cm,y=1cm,font=\small]
 \node at (1.55,2.52) {$C$ announces a split};
 \fill[sea!10,rounded corners] (0,.6) rectangle (1.4,2.04);
 \fill[rust!10,rounded corners] (1.7,.6) rectangle (3.1,2.04);
 \foreach \x/\y/\t/\col in {.7/1.68/1/sea,.7/.96/3/sea,2.4/1.68/2/rust,2.4/.96/4/rust}{
 \node[\col,circle,draw,fill=white,inner sep=2pt] at (\x,\y) {\t};}
 \node at (1.55,.15) {Keep crossing pairs};
 \draw[->,thick] (3.4,1.32)--(4.35,1.32);
 \node at (6.65,2.52) {$A$ announces its side};
 \node[align=center] at (6.65,1.32) {$a\in\{1,3\},\ b\in\{2,4\}$\\[4pt]
 $(1,2),\ (1,4),\ {\color{rust}\underline{(3,2)}},\ (3,4)$};
 \node at (6.65,.15) {$C$ corrects the sign of $(3,2)$};
 \draw[->,thick] (8.95,1.32)--(9.9,1.32);
 \node at (12.18,2.52) {Two independent labels};
 \foreach \y/\l/\r/\col in {1.75/A/C_1/sea,.89/B/C_2/rust}{
 \draw[\col,double,thick] (11.22,\y)--(13.14,\y);
 \node[circle,draw=\col,fill=white,minimum size=.65cm,inner sep=1.5pt] at (11.22,\y) {$\l$};
 \node[circle,draw=\col,fill=white,minimum size=.65cm,inner sep=1.5pt] at (13.14,\y) {$\r$};}
 \node at (12.18,.15) {One Bell pair per link};
\end{tikzpicture}
\caption{One branch at $D=4$. After both announcements the labels form a Cartesian product in superposition. The underlined pair carries a minus sign before correction.}\label{figsplit}
\end{figure}

For even $D$, $C$ can make the two labels independent while preserving their superposition. The following instrument gives two maximally entangled pairs of local dimension $D/2$ in every branch (Figure~\ref{figsplit}).

\begin{proof}[Proof of Theorem~\ref{thmd}, achievable rate]\label{recoverproof}
Put $h_D=D/2$, $n_D=2\binom{D-2}{h_D-1}$. For each $h_D$-subset $\mathcal I$ of the $D$ labels, $C$ uses the diagonal Kraus operator
\begin{equation}\label{rule}
 \Pi_{\mathcal I}\ket{\{i,j\}}=
 \frac{\mathbf 1\{|\mathcal I\cap\{i,j\}|=1\}}{\sqrt{n_D}}\,\ket{\{i,j\}} .
\end{equation}
Each pair crosses exactly $n_D$ subsets, since one chooses one of its two labels and $h_D-1$ others. Thus $\sum_{\mathcal I} \Pi_{\mathcal I}^*\Pi_{\mathcal I}=I$. Party $C$ announces $\mathcal I$.

Party $A$ projects onto the two sides and announces its side $J\in\{\mathcal I,\mathcal I^c\}$. Party $B$ is on $J^c$. For each surviving unordered pair there is now a unique order $(a,b)\in J\times J^c$. Party $C$ maps its record to $\ket a_{C_1}\ket b_{C_2}$ with sign $+1$ for $a<b$ and $-1$ for $a>b$, cancelling the sign in~\eqref{state}. This is an isometry on the surviving subspace. The normalized state is
\[
 \left(\frac1{\sqrt{h_D}}\sum_{a\in J}\ket a_A\ket a_{C_1}\right)
 \otimes
 \left(\frac1{\sqrt{h_D}}\sum_{b\in J^c}\ket b_B\ket b_{C_2}\right).
\]
Relabel locally using the announcements. For $D=2^\ell$ each input gives $\ell-1$ Bell pairs on each of $AC,BC$. Conversely $C$ can prepare $\Psi_D$ locally and teleport the $A,B$ registers using $\ell$ pairs on each link. Pooling the pairs yields $\lfloor n(\ell-1)/\ell\rfloor$ outputs. Together with~\eqref{recover} this gives
\[
       \frac{c_0/K-b_D}{s_D+c_0/K}\le 1-\mathcal R_{\cL}(D)\le \frac1\ell .
\]
Since $s_D=2\ell-1+\log(1-1/D)$ and $b_D\to0$, the two sides have order $1/\ell$ for fixed $\cL$.
\end{proof}

%% file: signed.tex
\section{Two-sided exchanges in growing dimensions}\label{sec:signed}

For ordinary generation the rates are nonnegative, so a factor $K$ suffices in~\eqref{sum}. With loans a generator must cancel at its full value. We will find an additive test that detects one chosen dimension much more strongly than the others. The key is to average over many more copies of one spectator in~\eqref{measure}.

\clearpage
\subsection{Varying the scale of the comparison}

Let $\cS$ be the cone of unnormalized separable positive operators. On Hermitian operators $J$ define the separable base norm and the partial transpose trace norm by
\[
 \beta(J)=\inf_{J=J_+-J_-,\ J_\pm\in\cS}\tr(J_++J_-),
 \qquad \nu(J)=\Trnorm{J^\Gamma}.
\]
Product projectors span the Hermitians, so $\beta$ is finite. Partial transpose preserves $\cS$, whence $\beta\ge\nu$. For $0<\theta<1$ set
\begin{equation}\label{norm}
 N_\theta(J)=\inf_{J=\sum_l J_l}\sum_l\beta(J_l)^{1-\theta}\nu(J_l)^\theta
\end{equation}
over finite Hermitian decompositions. Then $\nu\le N_\theta\le\beta$. Homogeneity and concatenation give a norm coinciding with trace on $\cS$. Write $W^{(\theta)}$ and $F^{(\theta)}$ for~\eqref{generic} with comparison set $\{T\ge0:N_\theta(T)\le1\}$.

\begin{lem}\label{theta}
The set satisfies Section~\ref{sec:comparison}. Thus
$F^{(\theta)}(\psi\otimes Y)\ge F^{(\theta)}(\psi)+Z(Y)$.
\end{lem}
\begin{proof}
Expanding products of separable differences gives submultiplicativity of $\beta$. Since $\nu$ is multiplicative, tensoring decompositions gives submultiplicativity of $N_\theta$. Also $\nu(T)\ge\tr T$ for positive $T$.

For a local instrument, $\sum_j\beta(\Lambda_j J)\le\beta(J)$ by applying the branches to a separable difference and summing traces. Likewise $\sum_j\nu(\Lambda_j J)\le\nu(J)$ by conjugating the Kraus operators on $B$ and contracting the trace norm of a Hermitian input under the flagged channel. Applying H\"older to each piece separately gives
\begin{align*}
 \sum_j N_\theta(\Lambda_j J)
 &\le\sum_l\sum_j\beta(\Lambda_j J_l)^{1-\theta}\nu(\Lambda_j J_l)^\theta\\
 &\le\sum_l\Big(\sum_j\beta(\Lambda_j J_l)\Big)^{1-\theta}
                  \Big(\sum_j\nu(\Lambda_j J_l)\Big)^\theta
 \le\sum_l\beta(J_l)^{1-\theta}\nu(J_l)^\theta .
\end{align*}
Taking the infimum gives the instrument property with $\omega_j=N_\theta(\Lambda_jT)$. The stated inequality is~\eqref{inc} with the factors interchanged.
\end{proof}

\begin{lem}\label{scales}
For $D\ge3$ and $n\ge1$,
\begin{align}
 W^{(\theta)}(\alpha_D)&\le a_\theta(D):=\min\{1,\log(1+2D^{-\theta})\},\label{smalltheta}\\
 W^{(\theta)}(\alpha_D^{\otimes n})&\ge n\,\ell_\theta(D),\quad
 \ell_\theta(D):=(1-\theta)c_0-\theta\log((D-1)/2).\label{bigtheta}
\end{align}
\end{lem}
\begin{proof}
By Lemma~\ref{sigmazero} write $\alpha_D=\sigma_0+\eta_D$ with $\eta_D=\sigma_0-\sigma_+$. Then $\beta(\eta_D)\le2$. Equation~\eqref{transpose} gives eigenvalues $-1/D$ once and $1/[D(D^2-1)]$ otherwise for $\eta_D^\Gamma$, so $\nu(\eta_D)=2/D$. Thus $N_\theta(\alpha_D)\le1+2D^{-\theta}$. Divide $\alpha_D$ by this bound for one candidate. The other is $\sigma_0$, which costs one bit.

For $P_D^{\otimes n}$ and every Hermitian $J$,
\[
 |\tr P_D^{\otimes n}J|\le2^{-nc_0}\beta(J),\qquad
 |\tr P_D^{\otimes n}J|\le ((D-1)/2)^n\nu(J).
\]
Use Proposition~\ref{sep} on both terms of a separable difference for the first, and $\|P_D^\Gamma\|_\infty=(D-1)/2$ for the second. Take their weighted geometric mean on each piece in~\eqref{norm} and sum. Taking the infimum gives $|\tr P_D^{\otimes n}J|\le2^{-n\ell_\theta(D)}N_\theta(J)$. The input passes the support test with certainty, giving~\eqref{bigtheta} by data processing.
\end{proof}

\clearpage
\subsection{Independence at separated dimensions}

\begin{prop}\label{independent}
Let $4\le D_1<\cdots<D_l$ with $D_{j+1}\ge D_j^{256}$ for each $j<l$. The evaluations $e_{\Psi_{D_j}}$ are linearly independent on $\Tests$.
\end{prop}
\begin{proof}
Suppose $\sum_j c_j E(\Psi_{D_j})=0$ for all $E\in\Tests$, with real coefficients not all zero. The cut entropy $Z$ belongs to $\Tests$ by entropy additivity and the argument of Section~\ref{sec:add} with $\cB$ the set of all positive operators of trace at most one. Choose $i$ maximizing $|c_i|64^{-i}$ and rescale so that $c_i=1$. Then
\[
 |c_j|\le64^{j-i},\qquad \sum_j c_j Z(\Psi_{D_j})=0 .
\]
Take $\theta=1/(16\log D_i)$. Since $c_0>1/5$, $\theta\le1/32$ and $\theta\log((D_i-1)/2)<1/16$, we have $\ell_\theta(D_i)>1/8$. For the other dimensions,
\begin{equation}\label{row}
 \sum_{j:c_j<0}|c_j|a_\theta(D_j)
 \le \sum_{h=1}^\infty64^{-h}+
 3\sum_{h=1}^\infty64^{h}2^{-16h}
 =\frac1{63}+\frac3{1023}<\frac18 .
\end{equation}
For $j<i$ use $a_\theta\le1$. For $j=i+h$ combine $\theta\log D_{i+h}\ge256^{h}/16\ge16h$ with the bound $\log(1+2x)\le3x$ for all $x\ge0$.

We now transfer the many-copy lower bound to one additive test. In~\eqref{measure} use $\cf=F^{(\theta)}$ and $\Xi=\Psi_{D_i}$. For the extra spectator take $\Xi^{\otimes a}$ with $a$ uniform on $\{0,\ldots,m_N-1\}$, where
\[
 m_N=\left\lceil N^2\left(1+\sum_{j=1}^N\log L_j\right)\right\rceil
\]
and $L_j$ is the total dimension of $\zeta_j$. Each original spectator satisfies \mbox{$\log\dim Y\le N\sum_{j=1}^N\log L_j$}. The extra average telescopes,
\begin{align*}
 \frac1{m_N}\sum_{a=0}^{m_N-1}\Delta_{\Xi^{\otimes a}\otimes Y} F^{(\theta)}(\Xi)
 &=\frac{F^{(\theta)}(\Xi^{\otimes m_N}\otimes Y)-F^{(\theta)}(Y)}{m_N}\\
 &\ge Z(\Xi)+\ell_\theta(D_i)-\frac{\log\dim Y}{m_N}\\
 &\ge Z(\Xi)+\ell_\theta(D_i)-1/N .
\end{align*}
Indeed Lemma~\ref{theta} retains $Z(Y)$ and~\eqref{bigtheta} bounds the divergence on the $m_N$ copies. The subtracted divergence on $Y$ is at most $\log\dim Y$. Averaging over the box and passing to the subsequence gives $E\in\Tests$ with
\[
 (E-Z)(\Xi)\ge \ell_\theta(D_i),\qquad
 0\le (E-Z)(\Psi_{D_j})\le a_\theta(D_j)
\]
by~\eqref{measure} and~\eqref{smalltheta}. Hence the relation must annihilate $E-Z$. Its value is strictly positive by~\eqref{row}, a contradiction.
\end{proof}

\begin{cor}[Two-sided exclusion]\label{large}
For any fixed finite list, only finitely many integers $D\ge3$ admit an exchange~\eqref{twolegs} for $\Psi_D$.
\end{cor}
\begin{proof}
If infinitely many dimensions worked for a list of length $k$, we could successively choose $k+1$ with the spacing of Proposition~\ref{independent}. Lemma~\ref{linear} puts all their evaluations in the span of the $k$ generator evaluations. This contradicts independence.
\end{proof}

\clearpage
\begin{cor}[Catalysts and additional parties]\label{catalyst}
The counting bound, the swap exclusion and the qualitative large-dimension exclusion of Corollary~\ref{large} persist with matched pure catalysts of log dimension $O(n)$ per leg. The impossibility of finite generation holds for every fixed number of parties at least three.
\end{cor}
\begin{proof}
Return the same catalyst in tensor product on each leg, with vanishing joint error. Even if it varies with the block, additivity cancels its value in Lemma~\ref{linear}. Its log dimension keeps the error cost sublinear. Apply the balance to $E_p$ for $A_d(p)=\sum_i z_i E_p(g_i)$, and to $E_p$ and $E_p\circ\pi$ for Corollary~\ref{symmetry}. The asymptotic $\mathrm{LOCCc}$ convention of Bennett et al.~\cite[Eqs.~(18)--(20)]{bprst} uses one fixed pure catalyst per copy. Its two copy counts may differ by $o(n)$. Use the larger count on both sides. Discard unused inputs or prepare missing outputs by teleportation at cost $o(n)$. This covers their catalytic setting.

Give extra laboratories pure product targets and group them with $C$. Each generator becomes a fixed triple, and the grouped laboratories can simulate the protocol.
\end{proof}

Gu, Wang and Qiu give genuinely $N$-partite GHZ-class targets arbitrarily close to GHZ up to local unitaries~\cite[Corollary~1 and Sec.~S4.5]{gwq}. For ordinary generation at vanishing error they allow correlations if the returned catalyst's marginal is unchanged~\cite[Sec.~S5.3]{gwq}.

%% file: discussion.tex
\section{Discussion}\label{sec:discuss}

The two records in~\eqref{stateX} can be chosen arbitrarily close to one another. The curves remain linearly independent on restricting $d$ to any open subinterval of $(0,1)$. One GHZ state can prepare one $X_d$ deterministically~\cite[Eq.~(S262)]{gwq}. Gu, Wang and Qiu also give a positive lower bound on the total cut entropy lost per copy on at least one target when $k$ pure generators prepare $k+1$ distinct family members under separable channels~\cite[Eqs.~(S323) and (S327)]{gwq}.

If the active types may vary with the block, a countable dense set of three-qubit states suffices. For each $n$ choose a member within trace distance $n^{-2}$ of the target. The identity channel in either direction incurs error at most $n\cdot n^{-2}$ on the tensor power, by telescoping. With fixed finite support per target the minimum is the continuum (Section~\ref{sec:count} and~\cite[Sec.~S4.3]{gwq}). How many fixed types suffice to keep the round-trip loss below a given tolerance for all three-qubit targets? How fast does this number grow as the tolerance decreases?

For the antisymmetric family it remains to determine the leading loss constant in Theorem~\ref{thmd}, to find an explicit threshold for Corollary~\ref{large} and to decide whether the evaluations $e_{\Psi_D}$ are independent without the spacing condition. The formulas for $X_d$ also raise a question about other states. For which marginals is the one-copy increment of $W_p$ in~\eqref{exactW} independent of every spectator? Such marginals give exact values without evaluating the limit~\eqref{measure}.

\paragraph{Note added.}
Gu, Wang and Qiu~\cite{gwq} (arXiv submission, 14 December 2026,
13:57:42 UTC) prove the same sharp bound of $k$ members for $k$
generators on the family $\chi_{(1-d)/2}=X_d$. Their count for
nonnegative supply rates holds even at fixed joint trace-distance
error below one. We became aware of Gu, Wang and Qiu~\cite{gwq}
after the first version of this paper was submitted.
The three-qubit result in this paper appears in
\href{https://doi.org/10.5281/zenodo.25218580}{Zenodo v2.0.0}
(record created 15~December 2026, 01:48:18~UTC). We allow signed
net rates in~\eqref{twolegs} with vanishing joint error. Our
curves~\eqref{profile} agree with their cut entropy plus marginal
intercept at $s=2/p-1$. Gu, Wang and Qiu also exclude the proposed
joint GHZ and Bell yield in each conversion direction~\cite[Fig.~1 and Secs.~S6.2--S6.3]{gwq}.
This paper and our work on general three-party states in
\href{https://doi.org/10.5281/zenodo.25204143}{Zenodo~v1.0.0}
(record created 14~December 2026, 17:26:05~UTC) both use the cut argument
of Linden, Popescu, Schumacher and Westmoreland~\cite[Eq.~(22)]{lpsw}, relative
entropy to a set of subnormalized operators, Winter's continuity argument~\cite[Lemma~7]{winter} and additive
tests for two-sided exchanges.

\clearpage
\section*{How this work was done}\phantomsection\label{method}
\addcontentsline{toc}{section}{How this work was done}

The language models named on the first page assisted with the mathematical arguments and their exposition. The calculation starts with two amplitude vectors related by a swap. Their cross entropy gives the stationary equation for the amplitude ratio. A quadratic form with an entrywise nonnegative square root then extends the scalar bound to matrix blocks. Integrating the derivative of the cross entropy separates curves whose values agree to many decimal places. Finite averages convert the resulting identities into constraints on reversible rates. For antisymmetric states the two calculations use swaps on replicas and partial transposition. Exact polynomial identities, rational enclosures and enumeration of measurement outcomes test finite instances of these arguments.

Theorem~\ref{thma}, Corollary~\ref{noregs} and Theorem~\ref{thmb} are formalized in Lean~4 with Mathlib. The proofs use only the standard axioms and are replayed by two independent kernels. Appendix~\ref{app:lean-proof} gives the scope, and the project is in the \hyperref[archive]{archive}.

%% file: checks.tex
\section{Reproducing the checks}\label{checks}

In the \hyperref[archive]{archive}'s ancillary directory run \mbox{\texttt{python -I -B run.py}} with Python 3.11 or later, assertions enabled and the standard library. It compares five outputs with the supplied text. Replace \texttt{run.py} with a program name for one check.

\begin{itemize}
\item \texttt{evaluation.py} checks the cleared polynomial identities in~\eqref{weights} for both signs, derivative numerators, the stationary value, all four Gram entries and the example after Proposition~\ref{exact}. It compares all eight swapped amplitudes and checks~\eqref{bellsum} at $p=3/2$. A reversed off-diagonal sign must fail.
\item \texttt{independence.py} encloses the entries of
$[A_{j/(k+2)}(1+i/(k+2))]_{i,j=1}^{k+1}$ for $1\le k\le8$ and excludes zero from each determinant interval. It checks~\eqref{sandwich} for $d=1/5,2/5,4/5$ at $p=1+1/b$ with $b=2,5,10,20,40,64$. For $p=1+a/b$ it sets $r=x^b$ in~\eqref{stationary}, bisects in $x$ and bounds logarithms by the $2\operatorname{arctanh} z$ series with a geometric tail bound. All bounds are rational. Repeating the first row in place of the last must give an interval containing zero.
\item \texttt{arithmetic.py} compares the partial transpose eigenvalue formulas at $D=2,3,4,8,16,64,256,1024$ and counts balanced crossings at $D=2,4,8,12$.
\item \texttt{matrices.py} checks positivity of $\sigma_+^\Gamma\pm\frac{D-1}{D+1}\alpha_D^\Gamma$ and $R_D^\Gamma\pm\alpha_D^\Gamma$ by rational elimination for $2\le D\le9$, checks all 24 permutation coefficients of~\eqref{swap} and tests oriented amplitudes for even $4\le D\le10$.
\item \texttt{verify.py} tests the measurement rules in \texttt{protocol.py}. It enumerates all tomography bases through dimension 16, both Bell tests over every axis and outcome, and every subset, pair and orientation for even $2\le D\le14$. It checks the three-phase average, the acceptance probabilities, rational comparisons in Corollary~\ref{five} and~\eqref{row}, and scalar identities for $R_D^\Gamma$ and $\eta_D^\Gamma$ at $3\le D\le512$. The basis and Pauli tests use small Gaussian integers represented exactly. The program must reject a missing phase correction and a reversed $Y$ sign.
\end{itemize}

The expected final line is \texttt{All five checks passed.} For example, at $k=8$ the determinant is negative and its absolute value is at least $2^{-118}$. The enclosures certify finite samples. The proofs for real parameters and unbounded block lengths are analytic.

%% file: lean.tex
\section{Scope of the Lean verification}\label{app:lean-proof}

The machine-checked results are Theorem~\ref{thma}, Corollary~\ref{noregs} and Theorem~\ref{thmb}. The verification includes the values~\eqref{profile} on the states $X_d$ of~\eqref{stateX}. No external mathematical result enters as a named hypothesis.

\paragraph{Exchanges.}
Each leg of~\eqref{twolegs} has its own sequence of block sizes. All four gross counts per copy stay bounded. Only the two differences per copy must converge to the same vector $\net$, whose entries may be negative. The error is half the trace norm of the difference on the entire designated output. The quantum communication budget is sublinear on every branch. The proof pays for a budget of $q$ qubits with $q$ Bell pairs on each of the three links, used by teleportation in either direction. The GHZ allowance of Section~\ref{sec:comparison} is an alternative.

For ordinary generation both borrowed counts vanish identically. Each target uses one finite sublist for both sequences, including types used at zero limiting rate. The bound rules out every finite generating set and hence every finite set of least cardinality.

\paragraph{The measures.}
The proof derives the local and spectator estimates needed from Lemmas~\ref{mon} and~\ref{continuity} for the comparison sets of Lemma~\ref{ballp}. The two Bell directions in Lemma~\ref{scalar} and the compression in Lemma~\ref{compression} give Proposition~\ref{exact} with an arbitrary spectator. In place of the diagonal subsequence in~\eqref{measure}, the proof takes an ultrafilter limit of finite-box averages of the same kind, letting the list of directions grow over finite sets. A unit shift changes only two faces of a box. The vanishing boundary error gives full additivity, and every constant increment survives the limit. This fixes the GHZ value and~\eqref{profile}. No uniqueness is asserted on general triples. For Lemma~\ref{output} the proof uses a threshold estimate on the mean squared error, so the constant in~\eqref{budget} is not verified.

\paragraph{Instruments.}
Local operations are completely positive maps with a trace-preserving sum. Each result may select a different continuation and a different final format. For general outcomes the output depends measurably on the outcome, as in Section~\ref{exchange}. One may request any finite set of disjoint measurable events with one format per event. The corresponding unnormalized density matrices must be simultaneous trace-distance limits of finite LOCC protocols that discard all other outcomes.

To pass to the integral, approximate the value at a pure state from below by a linear function of its projector. Such a bound passes through a classical flag even when the individual Kraus outcomes are hidden. Countably many bounds suffice across all formats. Selecting a sufficiently accurate bound at each outcome gives measurable cells. Exhausting these cells proves integrability and monotonicity on average. The continuity estimate is uniform after division by $1+\log L$.

\paragraph{Counting.}
The global measures give an analogue of~\eqref{balanceX}, namely $E_p(\psi)=\sum_i z_i E_p(g_i)$. Convergent subsequences of the bounded gross rates can be taken independently on the two legs. Their separate limits cancel. Every admitted profile therefore lies in a space of dimension at most $k$. The bounds~\eqref{sandwich} and~\eqref{deficit} give the independence in Corollary~\ref{indepX}, so at most $k$ overlaps are admitted.

\paragraph{Scope and reproduction.}
Theorems~\ref{thmc} and~\ref{thmd}, Lemma~\ref{linear}, Corollaries~\ref{rank}, \ref{bells} and~\ref{symmetry}, and Sections~\ref{sec:anti}--\ref{sec:signed} (including Corollaries~\ref{five}, \ref{large} and~\ref{catalyst}) are outside the verification. The Lean project is in the directory \texttt{anc/lean} of the \hyperref[archive]{archive} and at \href{https://github.com/Apsiape/no-finite-mregs-three-party/tree/v2.1.1/paper/anc/lean}{\nolinkurl{github.com/Apsiape/no-finite-mregs-three-party}}, tag \texttt{v2.1.1}. In a fresh clone run \mbox{\texttt{lake exe cache get}} and \mbox{\texttt{lake build}} (Lean 4.35.0, Mathlib \texttt{56a0058}). The command \mbox{\texttt{lake env lean Audit.lean}} lists each target's axioms. The run in \texttt{CLEAN-CLONE.md} used \texttt{v2.1.0} with identical proof sources and toolchain. The README also describes the full acceptance run. Its comparator checks two compilations of shared proof source, one modular and one with only Mathlib imports. The Lean kernel and Nanoda replay the exported proofs. The only permitted axioms are propositional extensionality, classical choice and soundness of quotients.